\documentclass[12pt]{article}
\pdfoutput=1

\makeatletter
\newif\ifkp@upRm
\DeclareSymbolFont{Letters}{OML}{jkp}{m}{n}
\DeclareMathSymbol{\partialup}{\mathord}{Letters}{128}
\DeclareMathSymbol{\DD}{D}{Letters}{128}
\makeatother

\usepackage{graphicx} 

\usepackage{amsmath}
\usepackage{amssymb}
\usepackage{graphicx}
\usepackage[dvipsnames]{xcolor}
\usepackage{soul}
\numberwithin{equation}{section}
\usepackage{array}
\usepackage{mathtools}
\usepackage{dsfont}
\usepackage{mathrsfs}

\usepackage{tikz}\usetikzlibrary{matrix,fit}
\usepackage{tikz-cd} 
\usepackage{varwidth}
\usepackage{enumerate}
\usepackage{appendix}
\usepackage{xfrac}
\usepackage{nicefrac}
\usepackage{stmaryrd}

\usepackage{geometry}
\usepackage{nicematrix}

\usepackage{amsthm}

\usepackage{ytableau}

\usepackage{titlesec}

\usepackage[
    backend=bibtex,
    style=alphabetic,
maxbibnames=99,
giveninits=true,
minalphanames=1,
maxalphanames=3,url=false
  ]{biblatex}

\bibliography{approximations.bib}

\usepackage{mathabx}
\usepackage{empheq}

\usepackage{setspace}

\usepackage{slashed}
\usepackage{upgreek}

\usepackage{tabstackengine}

\usepackage{wrapfig}
\usepackage[abs]{overpic}

\usepackage{float}

\DeclareMathAlphabet{\dutchcal}{U}{dutchcal}{m}{n}
\SetMathAlphabet{\dutchcal}{bold}{U}{dutchcal}{b}{n}
\DeclareMathAlphabet{\dutchbcal}{U}{dutchcal}{b}{n}

\fixTABwidth{T}

\newdimen\mytextwidth
\newcommand\rem[2][cyan!40!green]{\noindent\nobreak\hfil\penalty1000\hfilneg
\mytextwidth=\linewidth\advance\mytextwidth by 2mm
\begin{tikzpicture}[baseline=-\the\dimexpr\fontdimen22\textfont2\relax]\node[outer sep=0pt,draw=black,fill=#1,fill opacity=1,text opacity=1,rectangle,rounded corners]{\begin{varwidth}{\mytextwidth}\textcolor{white}{#2}\end{varwidth}};
\end{tikzpicture}\allowbreak
}

\newcommand\whiterem[2][white!]{\noindent\nobreak\hfil\penalty1000\hfilneg
\mytextwidth=\linewidth\advance\mytextwidth by 2mm
\begin{tikzpicture}[baseline=-\the\dimexpr\fontdimen22\textfont2\relax]\node[outer sep=0pt,draw=black,fill=#1,fill opacity=1,text opacity=1,rectangle,rounded corners,line width=1.5pt]{\begin{varwidth}{\mytextwidth}\textcolor{black}{#2}\end{varwidth}};
\end{tikzpicture}\allowbreak
}

\makeatletter
\newsavebox{\@brx}
\newcommand{\llangle}[1][]{\savebox{\@brx}{\(\m@th{#1\langle}\)}%
  \mathopen{\copy\@brx\kern-0.5\wd\@brx\usebox{\@brx}}}
\newcommand{\rrangle}[1][]{\savebox{\@brx}{\(\m@th{#1\rangle}\)}%
  \mathclose{\copy\@brx\kern-0.5\wd\@brx\usebox{\@brx}}}
\makeatother

\usepackage{bm}

\usepackage{tikz}
\usepackage{xparse}
\NewDocumentCommand{\xrightarrows}{ O{}O{} }{%
\mathrel{%
\vcenter{\hbox{%
\begin{tikzpicture}
  \node[minimum width=1cm,minimum height=1ex,anchor=south,align=center] (a){\text{\vphantom{hg}#1}\\[0.5ex] \vphantom{hg}#2};
  \draw[<-] ([yshift=0.35ex]a.west) -- ([yshift=0.35ex]a.east);
  \draw[->] ([yshift=-0.35ex]a.west) -- ([yshift=-0.35ex]a.east);
\end{tikzpicture}
}}%
}%
}

\renewbibmacro{in:}{}

\usepackage{mdframed}

\newbibmacro{string+doi}[1]{%
    \iffieldundef{doi}
      {%
        \iffieldundef{url}
          {#1}
          {\href{\thefield{url}}{#1}}%
      }
      {\href{https://doi.org/\thefield{doi}}{#1}}%
  }

\DeclareFieldFormat{title}{\usebibmacro{string+doi}{\mkbibemph{#1}}}
\DeclareFieldFormat[article]{title}{\usebibmacro{string+doi}{\mkbibquote{#1}}}

\newmdenv[
  topline=false,
  bottomline=false,
  rightline=false,
  linewidth=2pt,
  skipabove=\topsep,
  skipbelow=\topsep
]{siderules}

\newmdenv[
  topline=false,
  bottomline=false,
  linewidth=2pt,
  skipabove=\topsep,
  skipbelow=\topsep
]{siderulesright}

\makeatletter
\renewcommand{\@seccntformat}[1]{\csname the#1\endcsname.\quad}
\makeatother

\usepackage{xpatch}

\makeatletter
\renewcommand{\@chap@pppage}{
  \clear@ppage
  \thispagestyle{plain}
  \if@twocolumn\onecolumn\@tempswatrue\else\@tempswafalse\fi
  \null\vfil
  \markboth{}{}
  {\centering
   \interlinepenalty \@M
   \normalfont
   \MakeUppercase \appendixpagename\par}
  \if@dotoc@pp
    \addappheadtotoc
  \fi
  \vfil\newpage
  \if@twoside
    \if@openright
      \null
      \thispagestyle{empty}
      \newpage
    \fi
  \fi
  \if@tempswa
    \twocolumn
  \fi
}
\makeatother

\definecolor{navycol}{RGB}{100,150,160}
   \definecolor{pinkcol}{RGB}{242,55,55}
   \definecolor{greencol}{RGB}{50,205,50}

   \definecolor{bluecol}{RGB}{30,144,255}

 \allowdisplaybreaks

\usepackage{titlesec}

\titleformat*{\section}{\large\bfseries}
\titleformat*{\subsection}{\normalsize\bfseries}
\titleformat*{\subsubsection}{\normalsize\bfseries}
\titleformat*{\paragraph}{\large\bfseries}
\titleformat*{\subparagraph}{\large\bfseries}
\titlespacing{\author}{-5pt}{-5pt}{-5pt}[-5pt]

\makeatletter
\renewcommand\subsubsection{\@startsection{subsubsection}{3}{\z@}
                                     {-3.25ex\@plus -1ex \@minus -.2ex}
                                     {-1.5ex \@plus -.2ex}
                                     {\normalfont\normalsize\bfseries}}
\renewcommand\subsection{\@startsection{subsection}{3}{\z@}
                                     {-3.25ex\@plus -1ex \@minus -.2ex}
                                     {-1.5ex \@plus -.2ex}
                                     {\normalfont\normalsize\bfseries}}                                     
\makeatother

\usepackage{pgfplots}
\pgfplotsset{compat=1.15}
\usepackage{mathrsfs}
\usetikzlibrary{arrows}
\usepackage{afterpage}
\usepackage{emptypage}

\DeclareFontFamily{U}{solomos}{}
\DeclareErrorFont{U}{solomos}{m}{n}{10}
\DeclareFontShape{U}{solomos}{m}{n}{
  <-> s*[1.1]  gsolomos8r
}{}

   \usepackage{stmaryrd}

\usepackage{tikz}
\usetikzlibrary{arrows.meta}

\usepackage{indentfirst}

\usepackage{tocloft}
\let \savenumberline \numberline
\def \numberline#1{\savenumberline{#1.}}

\usepackage{etoolbox}
\patchcmd{\tableofcontents}{\@starttoc}{\vspace{-0.3cm}\@starttoc}{}{}

\usepackage{accents}

\usepackage{hyperref}
\hypersetup{
colorlinks=true,
linkcolor=PineGreen,
citecolor=Peach,
filecolor=purple,
urlcolor=Orchid,
breaklinks=true
}

\newtheorem{prop}{Proposition}
\newcommand{\RNum}[1]{\uppercase\expandafter{\romannumeral #1\relax}}

\newtheorem{corollary}{Corollary}

\newcounter{Chapcounter}

\newcommand{\chapter}[1] 
{ {\centering          
  \addtocounter{Chapcounter}{1} \Large \underline{\sffamily \texorpdfstring{\textbf{  Chapter \theChapcounter: ~#1}}{Lg}} }   
  \addcontentsline{toc}{section}{ \color{MidnightBlue} \texorpdfstring{Chapter ~}{Lg}\theChapcounter.\texorpdfstring{~~}{Lg} #1 }    
}

\usepackage{scalerel}

\title{\textbf{Approximating sigma models on groups} \vspace{0.7cm}}

\author{Andrew Kuzovchikov$^{\,a,\,b,\,c}$\footnote{Email:
 andrkuzovchikov@mail.ru}
\\  \vspace{0cm}  \\
{\small $a)$ 
\emph{Institute for Theoretical and Mathematical Physics,}} \\{\small \emph{Lomonosov Moscow State University, 119991 Moscow, Russia}}\\
{\small $b)$ 
\emph{Steklov
Mathematical Institute of Russian Academy of Sciences,}} \\{\small \emph{Gubkina str. 8, 119991 Moscow, Russia} }\\
{\small $c)$ \emph{HSE University, 6 Usacheva str., Moscow 119048, Russia}}
}

\date{}

\begin{document}

\ytableausetup{centertableaux}

\begin{titlepage}
\maketitle
\thispagestyle{empty}

\begin{abstract}
We show how to approximate one-dimensional sigma models on the compact classical Lie groups $\mathrm{U}(n)$, $\mathrm{SO}(n)$ and $\mathrm{Sp}(n)$ by single-site spin systems on Grassmannians. At the classical level, the spin dynamics reproduces the geodesic flow for a left-invariant metric on the corresponding group, with a momentum bound set by the spin parameter. At the quantum level, the spin Hamiltonian is unitarily equivalent to a finite-dimensional truncation of the Laplace-Beltrami operator $-\Delta$. Each eigenspace of $-\Delta$ is recovered in full at sufficiently large spin. For a family of metrics of Manakov-Mishchenko-Fomenko type on $\mathrm{U}(n)$, we reduce the spectral problem for $-\Delta$ to the simultaneous diagonalization of rational Gaudin Hamiltonians.
\end{abstract}

\end{titlepage}

\tableofcontents

\section{Introduction}
Integrable sigma models and their deformations are of special interest in modern mathematical and theoretical physics\footnote{See \cite{Hoare_2022} for a general introduction.}. In two dimensions, examples include the sausage deformation of the $\mathrm{O}(3)$ sigma model \cite{Fateev_1993}, Yang-Baxter deformations \cite{Klimc_k_2002,Delduc:2013fga,Alexandrov:2026ifj}, $\lambda$-deformations \cite{Sfetsos_2014,Georgiou:2016iom,Alfimov:2025syl} and elliptic deformations of the principal chiral model \cite{Cherednik_1981,Lacroix:2023qlz}. Several approaches to the construction and study of such models have been developed. These include four-dimensional Chern-Simons theory \cite{Costello:2019tri,Delduc_2020,Lacroix_2022,Levin:2022dnq}, affine Gaudin models \cite{Delduc_2019,Vicedo_2021,Lacroix_2025}, screening charges and integrable deformations of conformal field theories\footnote{For a related calculation of the beta function for current-current deformation of two-dimensional conformal field theories see \cite{Gamayun:2026zav}.} \cite{Fateev_2018,Bychkov:2025ftt,Alfimov:2026acp} and formulations in terms of Gross-Neveu models \cite{Bykov:2021dbk,Bykov:2023aab,Bykov:2023klm,Bykov:2024avp}. Despite these developments, a general understanding of integrable sigma models is still lacking, both classically and quantum mechanically. 

For the one-dimensional sigma models considered in the present work, the classical problem is to describe the geodesic flow on the target space, while the quantum problem is to determine the spectrum of the corresponding Laplace-Beltrami operator. Even for homogeneous spaces, however, an explicit description of both is known only for particular families of metrics. Let us briefly review some results in this setting. Methods for constructing integrable geodesic flows on homogeneous spaces were developed in \cite{Thimm,Paternain}, for left-invariant metrics on compact Lie groups see \cite{Mishchenko_1970,Manakov_1977,MiFom}. For a family of homogeneous metrics associated with chains of Lie subgroups, \cite{Souris_2023} gave an explicit description of the geodesics as orbits of products of one-parameter subgroups. On the quantum side, classical examples for which the full spectrum of the Laplace-Beltrami operator is known include flat tori \cite{berger1971spectre}, spheres and complex projective spaces \cite{berger1971spectre,IKEDA} and, more generally, compact Riemannian symmetric spaces\footnote{See also \cite{Wolf1976} for the rank-one case.} \cite{helgason1979differential,Takeuchi1994}. A representation-theoretic formula for the spectrum on compact naturally reductive spaces was obtained in \cite{agricola2025} and explicit spectra for several families of homogeneous principal bundles\footnote{For the general treatment of the Laplace-Beltrami operator on a Riemannian submersion with totally geodesic fibres see \cite{Bourguignon,Besson}.} were found in \cite{agricola2026explicitlaplacespectrahomogeneous}. For the full flag manifold of $\mathrm{SU}(3)$ with an arbitrary invariant metric, it was shown that the spectral problem reduces to a system of Bethe equations \cite{Bykov2026Sigma}. Here we are interested in the corresponding problem for compact Lie groups equipped with metrics of Manakov-Mishchenko-Fomenko type. One of our main goals is to show how for classical compact Lie groups the full Laplace-Beltrami spectrum can be recovered from the spectra of rational Gaudin Hamiltonians.

We take as our starting point Haldane observation \cite{HaldaneNonlin} that in the semiclassical, long-wavelength limit the antiferromagnetic Heisenberg chain with spin $S$ is described by a two-dimensional sigma model on $\mathcal{S}^2$ with topological angle $\theta=2\pi S$. This connection was later extended to other spin systems, giving rise to 2d sigma models on flag manifolds \cite{Bykov:2011ai,Bykov:2012am,Affleck1,Affleck2} and to Wess-Zumino-Witten models \cite{Affleck:1987ch}. There are also examples with a non-orientable target space: the low-energy theory of a spin-$1$ nematic can be described by a 2d sigma model on\footnote{For a discussion of when the $\mathbb{RP}^2$ model can be obtained from the $\mathcal{S}^2$ model by gauging the antipodal symmetry see \cite{Read:2026uhi}.} $\mathbb{RP}^2$ \cite{PhysRevB.68.052401}. Viewed from the sigma model side, the common idea is to find a spin chain that captures some of the properties of the sigma model already on the lattice and reproduces its dynamics in the appropriate continuum limit. Related approaches include $\mathrm{D}$-theory \cite{Brower:2003vy,Berenstein_2024} and $\mathrm{R}$-matrix constructions of integrable spin chains and their continuum limits\footnote{See also \cite{Murinov:2025xzx} for the classical $r$-matrix of the elliptic Ruijsenaars chain and \cite{Potapov:2025gki,Potapov:2025qro} for large-$N$ limits of spectral dualities involving Gaudin models.} \cite{Domanevsky:2025kga}. 

The same idea is particularly useful for one-dimensional sigma models. Here we keep the number of sites fixed and vary a parameter that sets the spin at each site. The aim is to find a spin system whose Hilbert space can be identified with a finite-dimensional subspace of $\mathcal{L}^2$ on the target space, and whose Hamiltonian is unitarily equivalent to the restriction of $-\Delta$ to that subspace. In this sense the truncation is exact: the eigenvalues retained at finite spin are already eigenvalues of $-\Delta$. Classically, the corresponding truncation restricts the geodesic flow to a region of bounded momenta. As the spin parameter tends to infinity, the momentum bound is removed and the full quantum spectrum is recovered. The difficulty is to find a spin system with these properties for a given target space and metric. Known examples include flag manifolds with invariant metrics\footnote{For the supersymmetric extension, which relates the Dolbeault and de Rham Laplacians to spin Hamiltonians see \cite{Bykov:2024wft}. For the extension to the magnetic case see \cite{Bykov:2025wvn}.} \cite{Bykov:2024tvb,Kuzovchikov:2025mwc,Bykov2026Sigma, Krivorol:2026egh} and, in particular, complex Grassmannians \cite{Bykov:2026auy}. A related construction for particles on two-dimensional spaces of constant curvature was developed in \cite{Bykov:2026tjt}. Even among homogeneous spaces, it is not clear which target spaces and metrics admit such a spin description. The known examples suggest a geometric starting point for this construction: the target space of the 1d sigma model appears as a Lagrangian submanifold of the classical phase space of the spin system. This leads us to look for a compactification of the cotangent bundle of the target space with the spin parameter setting the scale of the compactification symplectic volume. At each finite value of the spin parameter, we require an open dense subset of the compactification to be symplectomorphic to a region of bounded momenta with the target space itself identified with the zero section. In the large-spin limit, these regions exhaust the cotangent bundle. In the present paper we carry out this construction for the compact classical Lie groups $\mathrm{U}(n)$, $\mathrm{SO}(n)$, and $\mathrm{Sp}(n)$. The corresponding spin phase spaces are the Grassmannian $\mathrm{Gr}(n,2n)$, a connected component of the maximal orthogonal Grassmannian and the Lagrangian Grassmannian, respectively. We use these Grassmannians to construct finite-dimensional truncations of the quantum free-particle problem on the groups\footnote{For $\mathrm{U}(n)$, the truncation of the corresponding Hilbert space, i.e. $\mathcal{L}^2(\mathrm{U}(n))$, was described in \cite{Berenstein_2024} in terms of the Peter-Weyl decomposition. Drawing on the coherent-state construction of \cite{PhysRevD.63.085007}, the authors also proposed $\mathrm{Gr}(n,2n)$ as the corresponding spin phase space. Here we make this geometric picture explicit and show that the Grassmannian inner products converge to the usual $\mathcal{L}^2$-inner product in the large-spin limit.} and to study the Laplace-Beltrami spectrum for left-invariant metrics. We hope that this construction will also be useful for other homogeneous spaces of compact Lie groups.

The paper is organized as follows. In Section~\ref{SymplecticGeometry}, we describe the maximal Grassmannians as complex compactifications of the cotangent bundles of the compact classical Lie groups. We construct explicit symplectomorphisms between open dense subsets of these Grassmannians and regions of bounded momenta in the corresponding cotangent bundles. In Section~\ref{GrQuant}, we use these geometric observations to construct finite-dimensional approximations to the $\mathcal{L}^2$-spaces on the groups. We describe their decomposition into irreducible representations and study the large-spin limit of their inner products. Finally, in Section~\ref{physicsG}, we relate the free-particle problem on each group to a spin system whose phase space is the corresponding Grassmannian. For the Manakov-Mishchenko-Fomenko family of metrics on $\mathrm{U}(n)$, we express the spin Hamiltonian in terms of commuting Gaudin Hamiltonians and show how to recover the full Laplace-Beltrami spectrum from their joint spectra. We also discuss the generalizations to $\mathrm{SO}(n)$ and $\mathrm{Sp}(n)$ groups.

\section{Geometry of maximal Grassmannians and $\mathrm{T}^*\mathrm{G}$}\label{SymplecticGeometry}

In this section we shall describe a geometric correspondence between cotangent bundles of compact Lie groups and certain maximal Grassmannians. We begin with $\mathrm{G}=\mathrm{U}(n)$ and $\mathrm{Gr}(n,2n)$. The correspondence has two aspects: the Grassmannian provides a complex compactification of $\mathrm{T}^*\mathrm{U}(n)$, while its KKS form identifies an open dense subset with a bounded neighborhood of the zero section in the cotangent bundle. We shall later extend these observations to the pairs $\mathrm{SO}(n)$ and $\mathrm{SO}(2n)/\mathrm{U}(n)$, $\mathrm{Sp}(n)$ and $\mathrm{Sp}(2n)/\mathrm{U}(2n)$\footnote{Here $\mathrm{Sp}(n)$ denotes the compact symplectic group acting on $\mathbb{C}^{2n}$.}.

Let us first recall the description of a maximal Grassmannian\footnote{See \cite{griffiths2014principles} for a general treatment of Grassmannians.} $\mathrm{Gr}(n,2n)$. The manifold $\mathrm{Gr}(n,2n)$ consists of $n$-dimensional subspaces of $\mathbb{C}^{2n}$ and is naturally a homogeneous space:
\begin{align}
    \mathrm{Gr}(n,2n) =\frac{\mathrm{U}(2n)}{\mathrm{U}(n)\times\mathrm{U}(n)} =\frac{\mathrm{SU}(2n)}{\mathrm{S}\bigl(\mathrm{U}(n)\times\mathrm{U}(n)\bigr)}\,.
\end{align}
Here $\mathrm{S}\bigl(\mathrm{U}(n)\times\mathrm{U}(n)\bigr)$ denotes the subgroup whose elements have the determinant one. A point may be represented by a $2n\times n$ matrix\footnote{Sometimes we will call $\mathcal{Z}$ a frame.} $\mathcal{Z}$ of rank $n$, with columns forming a basis of the corresponding subspace. Changing this basis does not change the point, so we identify
\[
    \mathcal{Z}\sim\mathcal{Z}\cdot h\,, \qquad h\in\mathrm{GL}(n,\mathbb{C})\,.
\]
Using this gauge freedom, one can choose an orthonormal frame
\[           \mathcal{U}=\mathcal{Z}\bigl(\mathcal{Z}^{\dagger}\mathcal{Z}\bigr)^{-1/2}\,, \qquad \mathcal{U}^{\dagger}\mathcal{U}=\mathds{1}_n\,.
\]
The remaining freedom is right multiplication of $\mathcal{U}$ by an element of $\mathrm{U}(n)$.

The Grassmannian is also a coadjoint orbit of $\mathrm{SU}(2n)$ and therefore carries a natural Kirillov-Kostant-Souriau symplectic form \cite{kirillov2004lectures}. Its expression in terms of $\mathcal{U}$ is particularly simple:
\begin{align}
    \omega^p_{\text{KKS}} =-ip\,\mathrm{Tr}\bigl(d\mathcal{U}^{\dagger}\wedge d\mathcal{U}\bigr)\,.
    \label{KKSsymplectic}
\end{align}
We take $p>0$, so this form is compatible with the standard complex structure of the Grassmannian, making it a K\"ahler manifold. Geometrically, $p$ sets the symplectic volume; it will play a distinguished r\^{o}le in geometric quantization, which we will consider below. The group $\mathrm{SU}(2n)$ acts by left multiplication on $\mathcal{U}$. Its center can be absorbed into the right gauge action, therefore the effective action on the Grassmannian is that of $\mathrm{PSU}(2n)$.

To see the connection with a cotangent bundle, let us write a frame $\mathcal{Z}$ in block form:
\[
    \mathcal{Z}=\begin{pmatrix}\mathsf{Z}_1\\\mathsf{Z}_2\end{pmatrix}\,, \qquad \mathsf{Z}_1,\mathsf{Z}_2\in\operatorname{Mat}_{n\times n}(\mathbb{C})\,.
\]
Whenever $\mathsf{Z}_2$ is invertible, the gauge freedom brings it to what we will call the graph form 
\begin{align}
    \mathcal{Z}\sim\begin{pmatrix}\mathsf{Z}\\\;\,\mathds{1}_n\end{pmatrix}\,, \qquad \mathsf{Z}=\mathsf{Z}_1\mathsf{Z}_2^{-1}\,. \label{ParamOfZ}
\end{align}
It is also instructive to introduce what we will call the determinant-normalized graph representative defined for non-degenerate $\mathsf{Z}$:
\begin{align}
    \mathcal{Z}\sim\frac{1}{\left(\det\mathsf{Z}\right)^{1/2n}}\begin{pmatrix}\mathsf{Z}\\\;\,\mathds{1}_n\end{pmatrix}\,. \label{DetNormParamOfZ}
\end{align}
Let $\mathcal{X}$ be the subset on which both blocks $\mathsf{Z}_1$ and $\mathsf{Z}_2$ are invertible. It is open and dense\footnote{More precisely, $\mathcal{X}$ is the intersection of the two open dense Schubert cells defined by $\det\mathsf{Z}_1\ne0$ and $\det\mathsf{Z}_2\ne0$, respectively.}, and the graph coordinate gives a biholomorphic identification
\begin{align}
    \mathcal{X}\simeq\mathrm{GL}(n,\mathbb{C})\,. \label{DenseGraphChart}
\end{align}
Thus $\mathrm{Gr}(n,2n)$ is a compactification of $\mathrm{GL}(n,\mathbb{C})$ \cite{He_2002}. 

The graph description makes the relevant $\mathrm{U}(n)$ action transparent:
\[
    \mathsf{Z}\longmapsto g\cdot\mathsf{Z}\,, \qquad g\in\mathrm{U}(n)\,.
\]
It is induced by the block-diagonal matrices $\text{diag}(g,\mathds{1}_n)\in\mathrm{U}(2n)$ and extends to the whole Grassmannian. Equivalently, it defines a subgroup of $\mathrm{PU}(2n)\simeq\mathrm{PSU}(2n)$\footnote{An $\mathrm{SU}(2n)$ representative is $(\det g)^{-1/2n}\text{diag}(g,\mathds{1}_n)$. Different choices of the root differ by an element of the center, so its class in $\mathrm{PSU}(2n)$ is well defined.}.

On the other hand, polar decomposition gives a diffeomorphism between $\mathrm{GL}(n,\mathbb{C})$ and $\mathrm{T}^*\mathrm{U}(n)$ \cite{helgason1979differential,Hall:2000hib}. Indeed, every invertible matrix has a unique decomposition
\begin{align}
    &\mathsf{Z}=\mathsf{U}\mathsf{H}\,,
    \qquad \mathsf{U}\in\mathrm{U}(n)\,,\quad \mathsf{H}>0\,,\\
    &\text{where}\quad \mathsf{H}=\bigl(\mathsf{Z}^{\dagger}\mathsf{Z}\bigr)^{1/2}\,, \quad \mathsf{U}=\mathsf{Z}\bigl(\mathsf{Z}^{\dagger}\mathsf{Z}\bigr)^{-1/2}\,.\nonumber
\end{align}  
Since $-i\log\mathsf{H}$ ranges over all of $\mathfrak{u}(n)$, we obtain a diffeomorphism
\begin{align}
    \mathrm{GL}(n,\mathbb{C})&\longrightarrow\mathrm{U}(n)\times\mathfrak{u}(n) \simeq\mathrm{T}^*\mathrm{U}(n)\,,\label{PolarCotangentMap}\\
    \mathsf{U}\mathsf{H} &\longmapsto\bigl(\mathsf{U},-i\log\mathsf{H}\bigr)\,.
    \nonumber
\end{align}
Transporting the complex structure through \eqref{PolarCotangentMap} equips the cotangent bundle with its standard complex structure associated with the identification $\mathrm{T}^*\mathrm{U}(n) \simeq \mathrm{U}(n)\times\mathfrak{u}(n)$. Together with the canonical symplectic form, it defines a K\"ahler structure \cite{Hall:2000hib}.

We can summarize the above discussion as follows:
\begin{prop}[\cite{He_2002}]
    The Grassmannian $\mathrm{Gr}(n,2n)$ is a complex compactification of $\mathrm{T}^*\mathrm{U}(n)$ equipped with the complex structure induced by polar decomposition.
\end{prop}

Let us now turn to the symplectic structures. In left-trivialized coordinates $(\mathsf{U},\mathsf{K})$ on $\mathrm{T}^*\mathrm{U}(n)$, the Liouville one-form and the canonical symplectic form on the cotangent bundle are
\begin{align}
    \theta_{\mathrm{can}}&=-\mathrm{Tr}\bigl(\mathsf{K}\mathsf{U}^{\dagger}d\mathsf{U}\bigr)\,, &\omega_{\mathrm{can}}=-d\theta_{\mathrm{can}} &=d\,\mathrm{Tr}\bigl(\mathsf{K}\mathsf{U}^{\dagger}d\mathsf{U}\bigr)\,. \label{CanonicalCotangentForm}
\end{align}
The identification \eqref{PolarCotangentMap} cannot preserve the symplectic forms: the canonical symplectic volume of the cotangent bundle is infinite, whereas the KKS volume of $\mathcal{X}$ is finite. There is, however, a simple modification of the polar map which gives a symplectomorphism onto a bounded neighborhood of the zero section of $\mathrm{T}^* \mathrm{U}(n)$:

\begin{prop}\label{SymplectomorphismMap}
    For $p>0$, the map
    \begin{align}
        \Phi_p:\mathcal{X}&\longrightarrow\mathrm{U}(n)\times\mathfrak{U}_p \subset \mathrm{T}^*\mathrm{U}(n) \,,\label{ExplicitSymplecticMap}\\
        \mathsf{U}\mathsf{H}&\longmapsto \left(\mathsf{U},\mathsf{K}=-i\frac{p}{2}\frac{\mathsf{H}^2-\mathds{1}_n}{\mathsf{H}^2+\mathds{1}_n}\right)
        \nonumber
    \end{align}
    is a symplectomorphism, where\footnote{Here we use the standard operator norm on anti-Hermitian matrices, which is $\|\mathsf{K}\|_{\mathrm{op}} = \max_j |\lambda_j|$, where the $\lambda_j$'s are the eigenvalues of $i\mathsf{K}$.} $\mathfrak{U}_p =\{\mathsf{K}\in\mathfrak{u}(n):\|\mathsf{K}\|_{\mathrm{op}}<p/2\}\,$.
    Thus $(\mathcal{X},\omega^p_{\text{KKS}})$ is symplectomorphic to an open tubular neighborhood of the zero section in $\mathrm{T}^*\mathrm{U}(n)$.
\end{prop}
\begin{proof}
    We shall compare the canonical Liouville one-form \eqref{CanonicalCotangentForm} on $\mathrm{T}^*\mathrm{U}(n)$ with a Liouville one-form on $\mathcal{X}\subset\mathrm{Gr}(n,2n)$. The latter is given by
    \begin{align}
        \theta^p_{\text{KKS}} =ip\,\mathrm{Tr}\bigl(\mathcal{U}^{\dagger}d\mathcal{U}\bigr)\,, \label{LiouvilleOne-Form}
    \end{align}
    where $\mathcal{U}$ is obtained by orthonormalizing the determinant-normalized graph representative \eqref{DetNormParamOfZ}. Writing $\mathsf{Z}=\mathsf{U}\mathsf{H}$, we find
    \begin{align}
        \mathcal{U} =[\det\mathsf{U}^{\dagger}]^{1/2n}
        \begin{pmatrix}\mathsf{U}\mathsf{H}\\
        \;\,\mathds{1}_n\end{pmatrix}
        \bigl(\mathds{1}_n+\mathsf{H}^2\bigr)^{-1/2}\,.
        \label{Subst1}
    \end{align}
    Although the determinant root requires a local choice of branch, different branches give constant scalar unitary transition functions. Consequently, \eqref{LiouvilleOne-Form} defines a global one-form on $\mathcal{X}$, with $-d\theta^p_{\text{KKS}}=\omega^p_{\text{KKS}}|_{\mathcal{X}}$.

    Substituting \eqref{Subst1} into \eqref{LiouvilleOne-Form}, the terms involving $d\mathsf{H}$ cancel under the trace. The determinant factor contributes $-ip/2 \cdot(\det\mathsf{U})^{-1}d\det\mathsf{U}$, which we simplify using the Jacobi formula, i.e.  $(\det\mathsf{U})^{-1}d\det\mathsf{U}=\mathrm{Tr}(\mathsf{U}^{\dagger}d\mathsf{U})$. We arrive at
    \begin{align}
        &\theta^p_{\text{KKS}} =ip\,\mathrm{Tr}\left[ \left(\frac{\mathsf{H}^2}{\mathds{1}_n+\mathsf{H}^2}-\frac12\mathds{1}_n\right) \mathsf{U}^{\dagger}d\mathsf{U}\right] = -\mathrm{Tr}\bigl(\mathsf{K}\mathsf{U}^{\dagger}d\mathsf{U}\bigr)\,, \label{LiouvilleT*G}\\
        &\text{where}\quad\mathsf{K}:=-i\frac{p}{2}\frac{\mathsf{H}^2-\mathds{1}_n}{\mathsf{H}^2+\mathds{1}_n}\,.\nonumber
    \end{align}
    This is the canonical Liouville one-form (\ref{CanonicalCotangentForm}) on $\mathrm{T}^*\mathrm{U}(n)$, so taking the exterior derivative gives $\Phi_p^*\omega_{\mathrm{can}}=\omega^p_{\text{KKS}}|_{\mathcal{X}}$.

    Finally, the Cayley transform $\mathsf{H}\mapsto\mathsf{K}$ above maps the cone of positive-definite Hermitian matrices diffeomorphically onto $\mathfrak{U}_p$, with inverse
    \begin{align}
        \mathsf{H} =\left[\left(\mathds{1}_n+\frac{2i}{p}\mathsf{K}\right)\left(\mathds{1}_n-\frac{2i}{p}\mathsf{K}\right)^{-1} \right]^{1/2}\,.\label{InverseCayley}
    \end{align}
    This completes the proof.
\end{proof}

The embedded copy of $\mathrm{U}(n)$ given in the graph description by requiring $\mathsf{Z}\in \mathrm{U}(n)$ corresponds to $\mathsf{H}=\mathds{1}_n$ and is mapped onto the zero section of $\mathrm{T}^*\mathrm{U}(n)$. It follows that it is a Lagrangian submanifold of the Grassmannian\footnote{See also \cite{Tyurin2025Ample}} $\mathrm{Gr}(n,2n)$ \cite{Tyurin_2025}. The map $\Phi_p$ also intertwines the left $\mathrm{U}(n)$ action with its cotangent lift: left multiplication changes $\mathsf{U}$ and leaves $\mathsf{H}$ and, hence, $\mathsf{K}$, unchanged.

The two identifications (\ref{PolarCotangentMap}) and (\ref{ExplicitSymplecticMap}) describe different features of the same geometry. The logarithmic coordinate $-i\log\mathsf{H}$ ranges over the whole cotangent fiber and defines the complex compactification. The Cayley coordinate $\mathsf{K}$ in \eqref{ExplicitSymplecticMap} preserves the symplectic form and bounds the momenta. The latter identification is not holomorphic with respect to the complex structures considered above.

Finally, the bounds on momenta disappear as $p\rightarrow\infty$:
\[
    \mathfrak{U}_p\nearrow\mathfrak{u}(n)\,,\qquad \mathrm{U}(n)\times\mathfrak{U}_p\nearrow\mathrm{T}^*\mathrm{U}(n)\,.
\]
Every compact subset of the cotangent bundle is therefore contained in the image of $\Phi_p$ for sufficiently large $p$.

\subsection{$\mathrm{SO}(n)$ and $\mathrm{Sp}(n)$ cases.}\label{geometrySOSpCases}
We shall now extend the preceding discussion to $\mathrm{SO}(n)$ and $\mathrm{Sp}(n)$. The crucial observation, which we shall use extensively in what follows, is that both groups can be realized as subgroups of a unitary group $\mathrm{U}(\mathrm{N})$, for sufficiently large $\mathrm{N}$, preserving a non-degenerate bilinear form.

Specifically, $\mathrm{SO}(n)$ is the subgroup of $\mathrm{U}(n)$ defined by $g^t\, \mathds{1}_n \,g=\mathds{1}_n$ and $\det g=1$, while $\mathrm{Sp}(n)$ is the subgroup of $\mathrm{U}(2n)$ defined by $g^t\,\mathrm{J}_n \,g=\mathrm{J}_n$, where
\[
    \mathrm{J}_n=\begin{pmatrix}
        0&\mathds{1}_n\\
        -\mathds{1}_n&0
    \end{pmatrix}\,.
\]
To treat both cases simultaneously, let $\mathrm{G}$ denote either group, $\mathfrak{g}$ its Lie algebra, and $\mathcal{J}$ the matrix of the preserved bilinear form. We shall use the following notation:
\[
    (\mathrm{N},\mathcal{J})=
    \begin{cases}
        (n,\mathds{1}_n),&\mathrm{G}=\mathrm{SO}(n)\,,\\
        (2n,\mathrm{J}_n),&\mathrm{G}=\mathrm{Sp}(n)\,.
    \end{cases}
\]
Let us stress that $\mathfrak{g}$ is a Lie subalgebra of $\mathfrak{u}(\mathrm{N})$. Then, the natural inclusions of groups and Lie algebras give a symplectic embedding
\[
    i:\mathrm{T}^*\mathrm{G} \simeq\mathrm{G}\times\mathfrak{g} \lhook\joinrel\longrightarrow\mathrm{U}(\mathrm{N})\times\mathfrak{u}(\mathrm{N}) \simeq\mathrm{T}^*\mathrm{U}(\mathrm{N})\,.
\]
Indeed, the canonical Liouville one-form on $\mathrm{T}^*\mathrm{G}$ is simply the restriction of the one-form on $\mathrm{T}^*\mathrm{U}(\mathrm{N})$ given in \eqref{CanonicalCotangentForm}.

On the Grassmannian side, we can impose a similar restriction. To this end, let us introduce the complex bilinear form on
$\mathbb{C}^{2\mathrm{N}}$ with matrix
\[
    \widetilde{\mathcal{J}}=\begin{pmatrix}
        \mathcal{J}&0\\
        0&-\mathcal{J}
    \end{pmatrix}\,.
\]
The maximal isotropic subspaces with respect to this form are the points of $\mathrm{Gr}(\mathrm{N},2\mathrm{N})$ represented by matrices $\mathcal{Z}$ satisfying $\mathcal{Z}^{t}\widetilde{\mathcal{J}}\mathcal{Z}=0$. We denote by
$\mathcal{M}_{\mathrm{G}}\subset\mathrm{Gr}(\mathrm{N},2\mathrm{N})$
the connected component of this isotropic locus containing
the subspace represented by
\begin{align}
    \mathcal{Z}=\begin{pmatrix}
        \mathds{1}_\mathrm{N}\\
        \mathds{1}_\mathrm{N}
    \end{pmatrix}\,. \nonumber
\end{align}
These closed submanifolds are, respectively, a connected component of the maximal orthogonal Grassmannian\footnote{The full maximal orthogonal Grassmannian has two connected components. In the graph representation \eqref{ParamOfZ}, the component containing the graph of $\mathds{1}_n$ corresponds to matrices $\mathsf{Z}$ with determinant one, while the other component corresponds to matrices $\mathsf{Z}$ with determinant minus one.} and the Lagrangian Grassmannian:
\begin{align}
    \mathcal{M}_{\mathrm{G}}\simeq \begin{cases}
        \mathrm{SO}(2n)/\mathrm{U}(n),
        &\mathrm{G}=\mathrm{SO}(n),\\
        \mathrm{Sp}(2n)/\mathrm{U}(2n),
        &\mathrm{G}=\mathrm{Sp}(n).
    \end{cases}
    \label{ClassicalMaximalGrassmannians}
\end{align}
For a graph representative, the isotropy condition becomes
\begin{align}
    \mathcal{Z} =\begin{pmatrix}
        \mathsf{Z}\\
        \;\,\mathds{1}_\mathrm{N}
    \end{pmatrix}\,, \qquad \mathcal{Z}^{t}\widetilde{\mathcal{J}}\mathcal{Z} =\mathsf{Z}^{t}\mathcal{J}\mathsf{Z}-\mathcal{J}=0\,.
    \label{IsotropyCondGraphRepresen}
\end{align}
Together with the choice of component in the orthogonal case, this identifies the open dense graph locus $\mathcal{X}_{\mathrm{G}}\subset\mathcal{M}_{\mathrm{G}}$ with the complexification $\mathrm{G}_{\mathbb{C}}$. Thus the restriction on the graph coordinate is precisely $\mathsf{Z}\in\mathrm{G}_{\mathbb{C}}$ and $\mathcal{M}_\mathrm{G}$ is a compactification of $\mathrm{G}_{\mathbb{C}}$ \cite{He_2002}.

Polar decomposition respects this restriction. Indeed, for $\mathsf{Z}\in\mathrm{G}_{\mathbb{C}}$, its polar decomposition $\mathsf{Z}=\mathsf{U}\mathsf{H}$ has $\mathsf{U}\in\mathrm{G}$ and $\mathsf{H}>0$ satisfying
\[
    \mathsf{H}^{t}\mathcal{J}\mathsf{H}=\mathcal{J}\,.
\]
Then, it follows that $-i\log\mathsf{H}\in\mathfrak{g}$. Consequently, the polar map restricts to the usual identification \cite{Hall:2000hib}
\begin{align}
    \mathrm{G}_{\mathbb{C}} &\longrightarrow \mathrm{G}\times\mathfrak{g} \simeq\mathrm{T}^*\mathrm{G}\,,\\
    \mathsf{U}\mathsf{H} &\longmapsto \bigl(\mathsf{U},-i\log\mathsf{H}\bigr)\,.\nonumber
\end{align}
Summarizing above, we have arrived at the following proposition\footnote{See also \cite{ChenLeung2026}.}:
\begin{prop}[\cite{He_2002}]
    The Grassmannian $\mathcal{M}_{\mathrm{G}}$ is a complex
    compactification of $\mathrm{T}^*\mathrm{G}$ equipped
    with the complex structure induced by polar decomposition.
\end{prop}

A similar restriction applies to the symplectomorphism $\Phi_p$ of Proposition~\ref{SymplectomorphismMap}. To obtain its analogue for $\mathrm{G}$, it suffices to restrict $\Phi_p$ to $\mathcal{X}_{\mathrm{G}}$. Indeed, the Cayley momentum $\mathsf{K}$ is then anti-Hermitian and satisfies
\[
    \mathsf{K}^{t}\mathcal{J}
    +\mathcal{J}\mathsf{K}=0\,,
\]
so it belongs to $\mathfrak{g}$. The inverse Cayley transform \eqref{InverseCayley} respects the corresponding group constraint as well. Moreover, the symplectic forms on $\mathcal{M}_{\mathrm{G}}$ and $\mathrm{T}^*\mathrm{G}$ are the restrictions of $\omega^p_{\text{KKS}}$ and $\omega_{\mathrm{can}}$ on $\mathrm{Gr}(\mathrm{N},2\mathrm{N})$ and $\mathrm{T}^*\mathrm{U}(\mathrm{N})$, respectively. We therefore obtain the following generalization\footnote{In both cases, $\det\mathsf{Z}=1$ in the graph representation, so the determinant prefactor used in the proof for the unitary case may be omitted.}:
\begin{prop}\label{SymplectomorphismMapG}
    For $p>0$, the map
    \begin{align}
        \Phi^{\mathrm{G}}_p: \mathcal{X}_{\mathrm{G}} &\longrightarrow \mathrm{G}\times\mathfrak{G}_p \subset\mathrm{T}^*\mathrm{G}\,,\label{ExplicitSymplecticMapG}\\
        \mathsf{U}\mathsf{H} &\longmapsto \bigl(\mathsf{U},\mathsf{K}=-i\frac{p}{2} \frac{\mathsf{H}^2-\mathds{1}_\mathrm{N}}{\mathsf{H}^2+\mathds{1}_\mathrm{N}}\bigr)\,,\nonumber
    \end{align}
    is a symplectomorphism, where
    \[
        \mathfrak{G}_p =\left\{
            \mathsf{K}\in\mathfrak{g}:
            \|\mathsf{K}\|_{\mathrm{op}}<\frac{p}{2}
        \right\}\,.
    \]
    Thus $(\mathcal{X}_{\mathrm{G}}, \omega^p_{\text{KKS}}|_{\mathcal{X}_{\mathrm{G}}})$ is symplectomorphic to an open tubular neighborhood of the zero section in $\mathrm{T}^*\mathrm{G}$.
\end{prop}
As before, the neighborhoods $\mathrm{G}\times \mathfrak{G}_p$ exhaust $\mathrm{T}^*\mathrm{G}$ as $p\rightarrow\infty$. As a corollary, we see that $\mathrm{G}$, embedded as the locus $\mathsf{H} = \mathds{1}_\mathrm{N}$, is a Lagrangian submanifold of $\mathcal{M}_{\mathrm{G}}$.

\section{From quantization of Grassmannians to $\mathcal{L}^2\left(\mathrm{G}\right)$}\label{GrQuant}

In this section we will study in detail the relation between the geometric quantization of maximal Grassmannians and that of cotangent bundles of compact classical Lie groups. The usual recipe quantization procedure gives in the case of these cotangent bundles the $\mathcal{L}^2$-spaces of functions on the groups. Using the symplectomorphisms constructed in Section~\ref{SymplecticGeometry}, we shall show how geometric quantization of the corresponding Grassmannians provides finite-dimensional approximations to these Hilbert spaces. We will begin with $\mathrm{U}(n)$ and later extend the
discussion to $\mathrm{SO}(n)$ and $\mathrm{Sp}(n)$.

\subsection{Geometric quantization of $\mathrm{Gr}(n,2n)$.} Let us briefly sketch the geometric quantization of $\mathrm{Gr}(n,2n)$. As we have discussed above it is a K\"ahler manifold, so we will apply K\"ahler quantization technique\footnote{See \cite{Woodhouse1992} for the general setup.}. We start with the definition of the prequantum line bundle. In this case, it is the holomorphic line bundle $\mathcal{O}_{\mathrm{Gr}}(p)$ with a Hermitian connection of curvature $-i\omega^p_{\text{KKS}}$. In particular,
\begin{align}
    c_1\bigl(\mathcal{O}_{\mathrm{Gr}}(p)\bigr) =\left[\frac{\omega^p_{\mathrm{KKS}}}{2\pi}\right] =p\,c_1\bigl(\mathcal{O}_{\mathrm{Gr}}(1)\bigr)\,. \label{PrequantumClass}
\end{align}
The integrality condition for $c_1(\mathcal{O}_{\mathrm{Gr}}(p))$ requires $p$ to be an integer. We shall take $p>0$. Then the Hilbert space, which corresponds to $\mathrm{Gr}(n,2n)$, is $\mathrm{H}^0(\mathrm{Gr}(n,2n),\mathcal{O}_{\mathrm{Gr}}(p))$, the space of global holomorphic sections of the prequantum bundle, equipped with the inner product discussed below.

Remarkably, this space has a particularly simple representation-theoretic interpretation. The Borel-Weil-Bott theorem gives the following statement:
\begin{prop}[\cite{FultonHarris1991}]\label{GrassmannianBorelWeil}
    The space $\mathrm{H}^0(\mathrm{Gr}(n,2n),\mathcal{O}_{\mathrm{Gr}}(p))$ is an irreducible representation of $\mathrm{SU}(2n)$ of highest weight\footnote{Note that this $\mathrm{SU}(2n)$ representation is self-dual.} $p\omega_n$, where $\omega_n$ is the $n$-th fundamental weight. Its Young diagram is the rectangle with $n$ rows and $p$ columns:
    \begin{equation}
    \underbrace{\begin{ytableau}
        *(Emerald)~ & *(Emerald)~ & *(Emerald)\cdots & *(Emerald)~ & *(Emerald)~\\
        *(Emerald)\vdots & *(Emerald)\vdots & *(Emerald)\ddots & *(Emerald)\vdots & *(Emerald)\vdots\\
        *(Emerald)~ & *(Emerald)~ & *(Emerald)\cdots & *(Emerald)~ & *(Emerald)~
    \end{ytableau}}_{p\ \text{columns}}
    \left.\vphantom{\begin{ytableau}
        *(Emerald)~ & *(Emerald)~ & *(Emerald)\cdots & *(Emerald)~ & *(Emerald)~\\
        *(Emerald)\vdots & *(Emerald)\vdots & *(Emerald)\ddots & *(Emerald)\vdots & *(Emerald)\vdots\\
        *(Emerald)~ & *(Emerald)~ & *(Emerald)\cdots & *(Emerald)~ & *(Emerald)~
    \end{ytableau}}\right\} n\ \text{rows} \label{RectangularRep}
\end{equation}
\end{prop}
To be more concrete, we will now describe the bundle $\mathcal{O}_{\mathrm{Gr}}(p)$ and its sections explicitly. For this, we will need to depict the Pl\"ucker embedding of $\mathrm{Gr}(n,2n)$. As we have discussed, a point of $\mathrm{Gr}(n,2n)$ is represented by a rank-$n$ matrix $\mathcal{Z}$ of size $2n\times n$. For $1\leq i_1<\cdots<i_n\leq2n$, let $\Delta_{i_1,\ldots,i_n}(\mathcal{Z})$ denote the minor formed by rows with numbers $i_j$'s. Under a change of frame $\mathcal{Z}\mapsto\mathcal{Z}\cdot h$ for $h\in \mathrm{GL}(n,\mathbb{C})$, every minor is multiplied by the same factor $\det h$. The minors therefore naturally define homogeneous coordinates in some projective space and give an embedding
\begin{align}
    \mathcal{E}:\mathrm{Gr}(n,2n)&\hookrightarrow\mathbb{CP}^{\mathrm{M}-1}\,, \qquad \mathrm{M}=\frac{(2n)!}{n!\cdot n !}\,,\label{PluckerEmbedding}\\
    [\mathcal{Z}]&\longmapsto[\Delta_{i_1,\ldots,i_n}(\mathcal{Z})]_{i_1<\cdots<i_n}\,.\nonumber
\end{align}
The image of $\mathcal{E}$ is defined by the quadratic Pl\"ucker relations
\begin{align}
    \sum_{a=1}^{n+1}(-1)^{a-1} \Delta_{i_1,\ldots,i_{n-1},j_a}(\mathcal{Z}) \Delta_{j_1,\ldots,\widehat{j}_a,\ldots,j_{n+1}}(\mathcal{Z})=0\,, \label{PluckerRelations}
\end{align}
where the indices on each $\Delta$ are extended by antisymmetry and a repeated index gives zero. The hat denotes an omitted index. Using the Pl\"ucker embedding, we can now define $\mathcal{O}_{\mathrm{Gr}}(p)$ as a pullback of the usual $\mathcal{O}(p)$ bundle over~$\mathbb{CP}^{\mathrm{M} - 1}$:
\[
    \begin{array}{ccc}
        \mathcal{O}_{\mathrm{Gr}}(p)=\mathcal{E}^*\mathcal{O}(p) &\xrightarrow{\quad\phantom{\mathcal{E}}\quad}&\mathcal{O}(p)\\
        \bigg\downarrow&&\bigg\downarrow\\
        \mathrm{Gr}(n,2n)&\xrightarrow{\quad\mathcal{E}\quad}&\mathbb{CP}^{\mathrm{M}-1}\,.
    \end{array}
\]
This construction provides a concrete description of the global holomorphic sections of $\mathcal{O}_{\mathrm{Gr}}(p)$. Global holomorphic sections of $\mathcal{O}(p)$ on projective space are homogeneous polynomials of degree $p$ in its homogeneous coordinates. For the Pl\"ucker embedding, every section of $\mathcal{O}_{\mathrm{Gr}}(p)$ is the restriction of such a polynomial to the image of $\mathrm{Gr}(n,2n)$ under the Pl\"ucker embedding $\mathcal{E}$. Consequently\footnote{This means that two homogeneous polynomials represent the same section
precisely when their difference belongs to $\mathrm{I}_{\text{Pl}}$.},
\begin{align}
    \mathrm{H}^0\bigl(\mathrm{Gr}(n,2n),\mathcal{O}_{\mathrm{Gr}}(p)\bigr)=\bigl(\mathbb{C}[\Delta(\mathcal{Z})]/\mathrm{I}_{\text{Pl}}\bigr)_p\,, \label{PluckerSections}
\end{align}
where $\mathrm{I}_{\text{Pl}}$ is the ideal generated by \eqref{PluckerRelations} and the subscript denotes its degree-$p$ component. 

\subsection{Relation to $\mathcal{L}^2(\mathrm{U}(n))$.} We will now show that there is a natural embedding of $\mathrm{H}^0\bigl(\mathrm{Gr}(n,2n),\mathcal{O}_{\mathrm{Gr}}(p)\bigr)$ into $\mathcal{L}^2(\mathrm{U}(n))$. To this end, let us pass to the open dense subset
$\mathrm{Gr}(n,2n) \supset \mathcal{X}\simeq\mathrm{GL}(n,\mathbb{C})$.
We use the determinant-normalized graph representative introduced in Section \ref{SymplecticGeometry},
\begin{align}
    \mathcal{Z}=\frac{1}{(\det\mathsf{Z})^{1/2n}}
    \begin{pmatrix}\mathsf{Z}\\\;\,\mathds{1}_n\end{pmatrix}\,,
    \label{NormalizedGraphForSections}
\end{align}
for $\mathsf{Z} \in \mathrm{GL}(n,\mathbb{C})$. Each Pl\"ucker coordinate has the common factor $(\det\mathsf{Z})^{-1/2}$. After removing this factor, the coordinates are, up to signs, all minors of $\mathsf{Z}$, including the empty minor $1$, the matrix entries and $\det\mathsf{Z}$. The Pl\"ucker relations become trivial identities among these minors. Every section therefore has a scalar representative
\begin{align}
    \sigma(\mathsf{Z}) =\frac{\psi(\mathsf{Z})}{(\det\mathsf{Z})^{p/2}}\,, \label{sectionsRep}
\end{align}
where $\psi$ is a linear combination of products of at most $p$ minors of $\mathsf{Z}$. 

For \eqref{sectionsRep} to be a single-valued function on $\mathrm{GL}(n,\mathbb{C})$ in this trivialization, we shall henceforth take
\begin{align}
    p=2q\,,\qquad
    \mathcal{H}_q
    :=\mathrm{H}^0\bigl(\mathrm{Gr}(n,2n),
        \mathcal{O}_{\mathrm{Gr}}(2q)\bigr)\,.
    \label{EvenQuantizationLevels}
\end{align}
The restriction to even $p$ is needed for this scalar realization. Restriction to $\mathsf{Z} \in \mathrm{U}(n)$ now gives a linear map
\begin{align}
    r_q:\mathcal{H}_q&\longrightarrow\mathcal{L}^2(\mathrm{U}(n))\,, &\sigma\longmapsto\sigma|_{\mathrm{U}(n)}\,. \label{RestrictionToUnitaryGroup}
\end{align}
The map is injective: a holomorphic function on $\mathrm{GL}(n,\mathbb{C})$ that vanishes on its real form $\mathrm{U}(n)$ vanishes identically. We will modify this map below to obtain an isometric embedding.

There is also a natural inclusion $i_q:\mathcal{H}_q\hookrightarrow\mathcal{H}_{q+1}$. Let $\Delta_+$ and $\Delta_-$ denote the Pl\"ucker coordinates formed by the first and last $n$ rows, respectively. Multiplication of a section $s \in \mathcal{H}_q$ by the nonzero section $\Delta_+\Delta_-$ of $\mathcal{O}_{\mathrm{Gr}}(2)$ defines
\begin{align}
    i_q:\mathcal{H}_q&\hookrightarrow\mathcal{H}_{q+1}\,,& s \longmapsto(\Delta_+\Delta_-)\cdot s\,. \label{InclusionOfQuantizationLevels}
\end{align}
In the determinant-normalized graph representative, $\Delta_+\Delta_-=1$. Thus, this inclusion leaves the function $\sigma$ unchanged and sends $\psi$ to $(\det\mathsf{Z})\cdot \psi$. In this realization, the spaces $\mathcal{H}_q$ form an increasing sequence of spaces of regular
functions on $\mathrm{GL}(n,\mathbb{C})$ and
\begin{align}
    \mathcal{H}_\infty := \lim_{q\to\infty}\mathcal{H}_q = \mathbb{C}[\mathrm{GL}(n,\mathbb{C})] = \mathbb{C}[z_{ij},(\det\mathsf{Z})^{-1}]\,. \label{AlgebraicLimitOfSections}
\end{align}
Here the inductive limit is taken with respect to the inclusions $i_q$, and $z_{ij}$ are matrix elements of $\mathsf{Z}\in\mathrm{GL}(n,\mathbb{C})$. Indeed, each section is regular on $\mathrm{GL}(n,\mathbb{C})$. Conversely, every function $(\det\mathsf{Z})^k \cdot \mathcal{P}(\mathsf{Z})$ with $k\in\mathbb{Z}$ and $\mathcal{P}$ a polynomial in matrix entries belongs to $\mathcal{H}_q$ for sufficiently large $q$. Restricted to $\mathrm{U}(n)$, these functions are dense in
$\mathcal{L}^2(\mathrm{U}(n))$.

A related holomorphic description is provided by the generalized Segal-Bargmann transform \cite{Hall:2000hib, Hall:2001eqg}. For each $t>0$, it gives a unitary map from $\mathcal{L}^2(\mathrm{U}(n))$ onto the space of square-integrable holomorphic functions on $\mathrm{GL}(n,\mathbb{C})$ with respect to a so-called heat-kernel measure $\nu_t$. For every fixed $t>0$, the regular holomorphic functions representing $\mathcal{H}_q$ belong to this holomorphic Hilbert space. The inverse Segal-Bargmann transform, however, does not coincide with the restriction map \eqref{RestrictionToUnitaryGroup}.

Both $\mathcal{L}^2(\mathrm{U}(n))$ and $\mathcal{H}_q$ carry natural actions of $\mathrm{U}(n)\times\mathrm{U}(n)$. On $\mathcal{H}_q$, the action is given by
\begin{align}
    \bigl((g_L,g_R)\cdot\sigma\bigr)(\mathsf{Z})  =\sigma(g_L^{-1}\mathsf{Z}g_R)\,, \qquad g_L,g_R\in\mathrm{U}(n),
\end{align}
while on $\mathcal{L}^2(\mathrm{U}(n))$ it is given by the left and right regular actions. The restriction maps $r_q$ intertwine these actions. Let us now make the representation-theoretic relation between the two spaces explicit. We denote by $\mathrm{V}_\lambda$ the irreducible representation of $\mathrm{U}(n)$ with highest weight $\lambda=(\lambda_1\geq\cdots\geq\lambda_n)\in\mathbb{Z}^n$ and $\mathcal{V}_\lambda := \mathrm{V}_\lambda\otimes \mathrm{V}_\lambda^*$. We then obtain the following statement\footnote{For related rectangular-representation and coherent-state constructions, see \cite{PhysRevD.63.085007}.}:
\begin{prop}\label{FinitePeterWeylApproximation}
    As a $\mathrm{U}(n)\times\mathrm{U}(n)$ representation,
    \begin{align}
        \mathcal{H}_q = \bigoplus_{q\geq\lambda_1\geq\cdots\geq\lambda_n\geq-q} \mathrm{V}_\lambda\otimes \mathrm{V}_\lambda^*  = \bigoplus_{q\geq\lambda_1\geq\cdots\geq\lambda_n\geq-q} \mathcal{V}_\lambda \,.\label{FinitePeterWeylDecomposition}
    \end{align}
    In particular, under the left $\mathrm{U}(n)$ action, $\mathrm{V}_\lambda$ in this range occurs with multiplicity $\dim \mathrm{V}_\lambda$.
\end{prop}

\begin{proof}
    Recall that the restriction of an irreducible representation $\mathrm{V}_\alpha$ of $\mathrm{U}(m)$ to the standard block subgroup $\mathrm{U}(m-1)$ is multiplicity-free. Its irreducible summands $\mathrm{V}_\beta$ are characterized by the interlacing condition $\alpha_1\geq\beta_1\geq\alpha_2\geq\cdots \geq\beta_{m-1}\geq\alpha_m$ \cite{GoodmanWallach2009}.

    For the $\mathrm{U}(2n)$ rectangular representation with $n$ rows and $2q$ columns, the block-diagonal branching rule to $\mathrm{U}(n)\times\mathrm{U}(n)$ gives one copy of each pair
    \[
        \mathrm{V}_\mu\otimes\mathrm{V}_{\mu^c}\,, \qquad 2q\geq\mu_1\geq\cdots\geq\mu_n\geq0\,,\qquad \mu^c=(2q-\mu_n,\ldots,2q-\mu_1).
    \]
    This rule can be obtained by iterating the interlacing rule above and keeping track of the action of the second $\mathrm{U}(n)$ block.

    To obtain the action on $\mathcal{H}_q$, we must also take into account the determinant factor $(\det\mathsf{Z})^{-q}$ in \eqref{sectionsRep}. This centers the two block highest weights. Writing $\lambda_i=\mu_i-q$, they become $\lambda$ and $(-\lambda_n,\ldots,-\lambda_1)$, respectively. The resulting summands are therefore $\mathrm{V}_\lambda\otimes\mathrm{V}_\lambda^*$, with $q\geq\lambda_1\geq\cdots\geq\lambda_n\geq-q$, proving \eqref{FinitePeterWeylDecomposition}.
\end{proof}
As a simple corollary, we obtain the following
\begin{corollary}[\cite{Berenstein_2024}]
At the level of representation theory, we have
    \begin{align}
        \mathcal{H}_\infty =\mathop{\bigoplus}\limits_{\lambda_1\geq\cdots\geq\lambda_n} \mathrm{V}_\lambda\otimes \mathrm{V}_\lambda^*  =\mathop{\bigoplus}\limits_{\lambda_1\geq\cdots\geq\lambda_n} \mathcal{V}_\lambda  =\mathcal{L}^2(\mathrm{U}(n))\,. \label{CompletedPeterWeylLimit}
    \end{align} 
\end{corollary}
\begin{proof}
    As $q\to\infty$, we recover the Peter-Weyl decomposition\footnote{See also \cite{bump2013lie}.} \cite{Peter1927Die}. This gives \eqref{CompletedPeterWeylLimit} at the level of representation theory.
\end{proof}

So far, we have related the quantization of $\mathrm{Gr}(n,2n)$, $\mathcal{H}_q$, to that of $\mathrm{T}^*\mathrm{U}(n)$, $\mathcal{L}^2(\mathrm{U}(n))$, at the level of representation theory. We have shown that the restriction map $r_q$ embeds $\mathcal{H}_q$ into $\mathcal{L}^2(\mathrm{U}(n))$, and in the limit $q\to\infty$ the space $\mathcal{H}_q$ exhausts the whole $\mathcal{L}^2(\mathrm{U}(n))$. However, both $\mathcal{H}_q$ and $\mathcal{L}^2(\mathrm{U}(n))$ are Hilbert spaces, i.e. they are equipped with natural scalar products. It is therefore important to understand this relation at the level of Hilbert spaces. Thus, we shall answer two questions. The first is straightforward: can $r_q$ be modified to give an isometric embedding of $\mathcal{H}_q$ into $\mathcal{L}^2(\mathrm{U}(n))$? The second is more subtle: how does this modification behave as $q\to\infty$?

Let us start with the description of the natural scalar product on $\mathcal{H}_q$. As before, we will keep $p=2q$ for $q\in \mathbb{N}_0$. In the ordinary graph frame \eqref{ParamOfZ}, the K\"ahler potential is $p\log\det(\mathds{1}_n+\mathsf{Z}^{\dagger}\mathsf{Z})$. It determines the Hermitian metric on $\mathcal{O}_{\mathrm{Gr}}(p)$, while the symplectic form determines the volume form on $\mathrm{Gr}(n,2n)$. Combining these two ingredients, we define, for arbitrary $\sigma_1,\sigma_2\in\mathcal{H}_q$, the following inner product\footnote{The integration measure on $\mathrm{GL}(n,\mathbb{C})$ is the restriction of Lebesgue measure on the space of all $n\times n$ complex matrices, i.e. $d\mathsf{Z} = \prod_{i,j}dx_{ij}\,dy_{ij}$ for $z_{ij}=x_{ij}+iy_{ij}$.}:
\begin{align}
    (\sigma_1,\sigma_2)_p &=\mathrm{C}_{p,n}\int_{\mathrm{GL}(n,\mathbb{C})}d\mathsf{Z}\; \overline{\sigma_1(\mathsf{Z})}\,\sigma_2(\mathsf{Z}) \frac{|\det\mathsf{Z}|^p}{\det(\mathds{1}_n+\mathsf{Z}^{\dagger}\mathsf{Z})^{p+2n}}\nonumber\\
    &=\mathrm{C}_{p,n}\int_{\mathrm{GL}(n,\mathbb{C})}d\mathsf{Z}\; \frac{\overline{\psi_1(\mathsf{Z})}\,\psi_2(\mathsf{Z})}{\det(\mathds{1}_n+\mathsf{Z}^{\dagger}\mathsf{Z})^{p+2n}}\,.\label{MeasureOfSections}
\end{align}
Here we have used two different representations of elements of $\mathcal{H}_q$, cf. \eqref{sectionsRep}. The factors with exponent $p$ come from the Hermitian metric on the line bundle, while the remaining determinant factor comes from the volume form on $\mathrm{Gr}(n,2n)$. Indeed, writing $d\equiv\dim_{\mathbb{C}}\mathrm{Gr}(n,2n)=n^2$, we have
\begin{align}
    \frac{(\omega^p_{\mathrm{KKS}})^{\wedge d}}{d!} =\frac{(2p)^d}{\det(\mathds{1}_n+\mathsf{Z}^{\dagger}\mathsf{Z})^{2n}}d\mathsf{Z}\,. \label{GrassmannianVolumeInGraphCoordinates}
\end{align}
We fix the normalization constant $\mathrm{C}_{p,n}$ by requiring $\|\sigma = 1\|_p^2=(1,1)_p=1$. Its value is\footnote{See \cite[Eq.~(5.3a.4)]{mathai2022multivariate} for the general expression of the related matrix beta integral.}
\begin{align}
    \mathrm{C}_{p,n}=\frac{1}{\pi^{n^2}} \prod_{j=1}^n \frac{(j-1)!\,(p+n+j-1)!}{(p/2+j-1)!^2}\,. \label{NormalizationOfSections}
\end{align}
The inner product \eqref{MeasureOfSections} is invariant under $\mathrm{U}(n)\times\mathrm{U}(n)$, and the summands $\mathcal{V}_\lambda$ in \eqref{FinitePeterWeylDecomposition} are irreducible and pairwise inequivalent for this group. Consider two representations $\mathcal{V}_\lambda$ and $\mathcal{V}_\mu$ in $\mathcal{H}_q$. Since the group action is unitary, the orthogonal projection onto $\mathcal{V}_\lambda$ commutes with this action. Its restriction to $\mathcal{V}_\mu$ is therefore an intertwining operator from $\mathcal{V}_\mu$ to $\mathcal{V}_\lambda$. For $\lambda\ne\mu$, this operator vanishes by Schur lemma. Thus, for $\sigma_1^\lambda\in\mathcal{V}_\lambda$ and $\sigma_2^\mu\in\mathcal{V}_\mu$, we have
\begin{align}
    (\sigma_1^\lambda,\sigma_2^\mu)_p=0\,, \quad \text{if}\quad\lambda\ne\mu\,. \label{OrthogonalityOfPeterWeylBlocks}
\end{align}
After restriction to $\mathrm{U}(n)$, the same summands are orthogonal for the usual inner product on $\mathcal{L}^2(\mathrm{U}(n))$. On each summand, the two invariant positive-definite inner products differ by a positive scalar. Thus, there is a unique $\mathrm{R}_q^\lambda>0$ such that
\begin{align}
    \|\sigma\|_{2q}^2 =(\mathrm{R}_q^\lambda)^2 \|\sigma|_{\mathrm{U}(n)}\|_{\mathcal{L}^2}^2 \qquad\text{for }\sigma\in\mathcal{V}_\lambda\,. \label{BlockwiseNormCorrection}
\end{align}
Consequently, the map
\begin{align}
    \mathcal{E}_q:\mathcal{H}_q&\hookrightarrow \mathcal{L}^2(\mathrm{U}(n))\,,\nonumber\\
    \sigma\in\mathcal{V}_\lambda &\longmapsto \mathrm{R}_q^\lambda\,\sigma|_{\mathrm{U}(n)} \label{IsometricEmbeddingOfSections}
\end{align}
is an equivariant isometric embedding. The factor $\mathrm{R}_q^\lambda$ depends only on $q$ and the representation label $\lambda$.

We are primarily interested in the large $q$ limit, since $\mathcal{H}_q$ exhausts the whole $\mathcal{L}^2(\mathrm{U}(n))$ as $q\to\infty$. In this limit, we do not need the exact values of the factors $\mathrm{R}_q^\lambda$ but only their asymptotic behaviour for fixed $\lambda$. To study this behaviour, it is instructive to work directly with \eqref{MeasureOfSections} and use the symplectomorphism from Proposition~\ref{SymplectomorphismMap}. In the coordinates $(\mathsf{U},\mathsf{K})$ from this proposition, the symplectic form is simply $d\,\mathrm{Tr}(\mathsf{K}\mathsf{U}^{\dagger}d\mathsf{U})$,
while the factor coming from the Hermitian metric becomes
\begin{align}
    \frac{|\det\mathsf{Z}|^p}{\det(\mathds{1}_n+\mathsf{Z}^{\dagger}\mathsf{Z})^p} =2^{-np} \det\left(\mathds{1}_n+\frac{4\mathsf{K}^2}{p^2}\right)^{p/2}\,. \label{SectionMetricInCayleyCoordinates}
\end{align}
Note that in the coordinates $(\mathsf{U},\mathsf{K})$ the symplectic volume measure in \eqref{GrassmannianVolumeInGraphCoordinates} is proportional to $d\mathsf{U}d\mathsf{K}$, where $d\mathsf{U}$ is a normalized Haar measure and $d\mathsf{K}$ is the usual measure on $\mathfrak{u}(n)$. Taking into account all constants, we arrive at 
\begin{align}
    &(\sigma_1,\sigma_2)_p =\frac{v_n \mathrm{C}_{p,n}}{(2p)^d}\,2^{-np} \int_{\mathrm{U}(n)}d\mathsf{U} \int_{\mathfrak{U}_p}d\mathsf{K}\; \overline{\sigma_1(\mathsf{U}\mathsf{H}(\mathsf{K}))}\sigma_2(\mathsf{U}\mathsf{H}(\mathsf{K}))\nonumber\\
    &\hspace{50mm}\times \det\left(\mathds{1}_n+\frac{4\mathsf{K}^2}{p^2}\right)^{p/2}\,, \label{InnerProductInCayleyCoordinates}\\
    &\text{where}\quad v_n:=\frac{(2\pi)^{n(n+1)/2}}{\prod_{j=1}^n(j-1)!}.\nonumber
\end{align}
Here $v_n$ denotes the volume of $\mathrm{U}(n)$, $\mathsf{H}(\mathsf{K})$ is given by \eqref{InverseCayley} and $\mathfrak{U}_p = \{\mathsf{K}\in \mathfrak{u}(n) : \|\mathsf{K}\|_{\text{op}} < p/2\}$, cf. Proposition \ref{SymplectomorphismMap}. 

We now have all the tools to study the limit $q\to\infty$ and can state the main proposition of this section:
\begin{prop}\label{MetricPeterWeylApproximation}
    Let $\sigma_1,\sigma_2\in\mathcal{H}_{q_0}$ for some fixed $q_0\in\mathbb{N}_0$. Using the inclusions $i_q$ from \eqref{InclusionOfQuantizationLevels}, we regard these sections as elements of $\mathcal{H}_q$ for $q\geq q_0$ and thus of $\mathcal{H}_\infty$. Then their limiting inner product satisfies
    \[
        \lim_{q\to\infty}(\sigma_1,\sigma_2)_{2q}
        =(\sigma_1|_{\mathrm{U}(n)},
          \sigma_2|_{\mathrm{U}(n)})_{\mathcal{L}^2}\,.
    \]
    Consequently, restriction to $\mathrm{U}(n)$ extends to an isometric isomorphism from the completion of $\mathcal{H}_\infty$ with respect to this limiting inner product onto $\mathcal{L}^2(\mathrm{U}(n))$.
\end{prop}
\begin{proof}
    Consider the inner product \eqref{InnerProductInCayleyCoordinates} of the two sections $\sigma_1,\sigma_2 \in \mathcal{H}_{q_0}$, regarding them as elements of $\mathcal{H}_q$ for $q\geq q_0$, and let us rescale:
    \begin{align}
        \mathsf{K} = \sqrt{\frac{p}{2}}\widetilde{\mathsf{K}}\,.
    \end{align}
    Now $\widetilde{\mathsf{K}}$ belongs to the rescaled domain $\widetilde{\mathfrak{U}}_p$. We absorb the Jacobian of the rescaling $(p/2)^{d/2}$ into the prefactor of the integral in \eqref{InnerProductInCayleyCoordinates}. We can now take the limit $p=2q\to \infty$. By Stirling formula, the prefactor satisfies 
    \begin{align}
        \frac{v_n\mathrm{C}_{p,n}}{(2p)^d}\,2^{-np}\left(\frac p2\right)^{d/2}\longrightarrow\pi^{-d/2}\,. \label{GaussianNormalizationLimit}
    \end{align}
    At the same time, the domain $\widetilde{\mathfrak{U}}_p$ exhausts the whole $\mathfrak{u}(n)$ and we have the following limits of the expression under the integral:
    \begin{align}
        &\det\left(\mathds{1}_n+\frac{2\widetilde{\mathsf{K}}^2}{p}\right)^{p/2} \longrightarrow e^{\mathrm{Tr}\,\widetilde{\mathsf{K}}^2}\,,\nonumber\\
        &\mathsf{H}\bigl(\sqrt{p/2}\,\widetilde{\mathsf{K}}\bigr)=\left[
            \left(\mathds{1}_n+i\sqrt{2/p}\,\widetilde{\mathsf{K}}\right)
            \left(\mathds{1}_n-i\sqrt{2/p}\,\widetilde{\mathsf{K}}\right)^{-1}
        \right]^{1/2}
        \longrightarrow\mathds{1}_n\,.
        \label{GaussianAndUnitaryLimits}
    \end{align}
    Combining these limits, we arrive at
    \begin{align}
        \lim_{q\to\infty}(\sigma_1,\sigma_2)_{2q} =\pi^{-d/2}\int_{\mathfrak{u}(n)}d\widetilde{\mathsf{K}}\,e^{\mathrm{Tr}\,\widetilde{\mathsf{K}}^2}\cdot\int_{\mathrm{U}(n)}d\mathsf{U}\; \overline{\sigma_1(\mathsf{U})}\,\sigma_2(\mathsf{U})\nonumber\\
        =(\sigma_1|_{\mathrm{U}(n)}, \sigma_2|_{\mathrm{U}(n)})_{\mathcal{L}^2}\,,\label{LimitOfGrassmannianInnerProducts}
    \end{align}
    where we have used the fact that the integral over $\widetilde{\mathsf{K}}$ gives just $\pi^{d/2}$. Since restriction is injective and its image is dense in $\mathcal{L}^2(\mathrm{U}(n))$, it extends to the stated isometric isomorphism of the completion of $\mathcal{H}_\infty$.

    Let us briefly justify taking the limit under the integral. Put $p_0=2q_0$. The pointwise Hermitian norms of our sections $\sigma_1,\sigma_2$ are bounded on $\mathrm{Gr}(n,2n)$, so there is a constant $C$ such that
    \[
        \left| \overline{\sigma_1(\mathsf{Z})}\sigma_2(\mathsf{Z})\right|\frac{|\det\mathsf{Z}|^{p_0}}{\det(\mathds{1}_n+\mathsf{Z}^{\dagger}\mathsf{Z})^{p_0}}\leq C\,.
    \]
    For $p\geq 2p_0$, using \eqref{SectionMetricInCayleyCoordinates} and adjusting $C$, we then obtain in the rescaled coordinates
    \begin{align*}
        \left| \overline{\sigma_1(\mathsf{Z})}\sigma_2(\mathsf{Z})\right| \det\left( \mathds{1}_n+\frac{2\widetilde{\mathsf{K}}^2}{p}\right)^{p/2}\leq C\det\left( \mathds{1}_n+\frac{2\widetilde{\mathsf{K}}^2}{p} \right)^{(p-p_0)/2} \leq C e^{\frac{1}{2}\mathrm{Tr}\,\widetilde{\mathsf{K}}^2}\,.
    \end{align*}
    The right-hand side is integrable and independent of $p$. Extending the rescaled integrands by zero outside $\widetilde{\mathfrak{U}}_p$, we can therefore apply the dominated convergence theorem.
\end{proof}
Thus the restriction of $\mathcal{H}_q$ to $\mathrm{U}(n)$ need not be isometric at finite $q$ but on every fixed $\mathcal{V}_\lambda$ one has $\mathrm{R}_q^\lambda\to1$ as $q\to\infty$ and so the Grassmannian inner product recover the usual inner product on $\mathcal{L}^2(\mathrm{U}(n))$.

\subsection{$\mathrm{SO}(n)$ and $\mathrm{Sp}(n)$ cases.}\label{RepSOandSp}
Let us now discuss what happens when we turn to the $\mathrm{SO}(n)$ and $\mathrm{Sp}(n)$ cases. We will keep the notation of Section~\ref{geometrySOSpCases} for consistency. In these cases, we shall work with the quantization of $\mathcal{M}_{\mathrm{G}}$. The relevant line bundle\footnote{Here $\mathcal{O}_{\mathrm{G}}(1)$ denotes the restricted Pl\"ucker bundle. In the symplectic case it is the ample generator of the Picard group. In the orthogonal case, its square root, denoted by $\mathcal{O}_{\mathrm{SO}}(1/2)$, is the spinor line bundle and the ample generator. We will work with integer $p$.} $\mathcal{O}_{\mathrm{G}}(p)$ is the pullback of $\mathcal{O}_{\mathrm{Gr}}(p)$ under the embedding of $\mathcal{M}_{\mathrm{G}}$ into $\mathrm{Gr}(\mathrm{N},2\mathrm{N})$, for $p\in\mathbb{N}_0$ \cite{Penkov_2026}. It is a prequantum bundle for the restricted KKS form.

Let us denote the space of global holomorphic sections of $\mathcal{O}_{\mathrm{G}}(p)$ by $\mathcal{H}^{\mathrm{G}}_p$. By the Borel-Weil-Bott theorem, it is an irreducible representation of $\mathrm{SO}(2n)$ in the orthogonal case and of $\mathrm{Sp}(2n)$ in the symplectic case \cite{FultonHarris1991}. Every section is obtained by restricting a section from $\mathrm{H}^0(\mathrm{Gr}(\mathrm{N},2\mathrm{N}), \mathcal{O}_{\mathrm{Gr}}(p))$. To obtain an explicit description, we restrict the polynomial numerators in \eqref{sectionsRep} to $\mathsf{Z}\in\mathrm{G}_{\mathbb{C}}$. Note that the determinant prefactor is absent because $\det\mathsf{Z}=1$. There is a natural inclusion $i^{\mathrm{G}}_p:\mathcal{H}^{\mathrm{G}}_p\hookrightarrow\mathcal{H}^{\mathrm{G}}_{p+1}$, given in the scalar representation simply by $i^{\mathrm{G}}_p(\sigma)=\sigma$ for $\sigma \in \mathcal{H}_p^\mathrm{G}$, and
\begin{align}
    \mathcal{H}^{\mathrm{G}}_\infty:=\lim_{p\to\infty}\mathcal{H}^{\mathrm{G}}_p=\mathbb{C}[\mathrm{G}_{\mathbb{C}}]\,.\label{AlgebraicLimitOfSectionsG}
\end{align}
Restriction to the compact real form $\mathrm{G}$ gives injective and $\mathrm{G}\times\mathrm{G}$-equivariant maps
\begin{align}
    r^{\mathrm{G}}_p:\mathcal{H}^{\mathrm{G}}_p &\longrightarrow\mathcal{L}^2(\mathrm{G})\,, &\sigma&\longmapsto\sigma|_{\mathrm{G}}\,.\label{RestrictionToGroupG}
\end{align}
As in the $\mathrm{U}(n)$ case, we see that $\mathcal{H}^{\mathrm{G}}_\infty$ recovers $\mathcal{L}^2(\mathrm{G})$ at the level of representation theory. Note, in contrast to the $\mathrm{U}(n)$ case, we do not need $p$ to be even.  

Turning to inner products, the natural inner product on $\mathcal{H}^{\mathrm{G}}_p$ is given by
\begin{align}
    &(\sigma_1,\sigma_2)^{\mathrm{G}}_p=\mathrm{C}^{\mathrm{G}}_{p,\mathrm{N}}\int_{\mathrm{G}_{\mathbb{C}}}\frac{\overline{\sigma_1(\mathsf{Z})}\,\sigma_2(\mathsf{Z})} {\det(\mathds{1}_{\mathrm{N}} +\mathsf{Z}^{\dagger}\mathsf{Z})^{p}}\,d\mu_{\mathcal{M}_{\mathrm{G}}}\,,\\
    &\text{where} \quad d\mu_{\mathcal{M}_{\mathrm{G}}}:=\frac{\bigl(\omega^1_{\mathrm{KKS}}|_{\mathcal{M}_{\mathrm{G}}}\bigr)^{\wedge \dim_{\mathbb{C}}\mathcal{M}_{\mathrm{G}}}}{(\dim_{\mathbb{C}}\mathcal{M}_{\mathrm{G}})!}\,.\nonumber
\end{align}
As before, the normalization constant is fixed by $(1,1)_p^{\mathrm{G}} = 1$.

To find the relation between this inner product and the natural inner product on $\mathcal{L}^2(\mathrm{G})$, we repeat the steps from the proof of Proposition~\ref{MetricPeterWeylApproximation}, using the restricted symplectomorphism of Proposition~\ref{SymplectomorphismMapG}, and obtain:
\begin{prop}\label{MetricPeterWeylApproximationG}
    Let $\sigma_1,\sigma_2\in\mathcal{H}^{\mathrm{G}}_{p_0}$ for some $p_0\in \mathbb{N}_0$. Then
    \[
        \lim_{p\to\infty}(\sigma_1,\sigma_2)^{\mathrm{G}}_p=(\sigma_1|_{\mathrm{G}},\sigma_2|_{\mathrm{G}})_{\mathcal{L}^2}\,.
    \]
    Thus, restriction to $\mathrm{G}$ defines an isometric isomorphism from the completion of $\mathcal{H}^{\mathrm{G}}_\infty$ with respect to this limiting inner product onto  $\mathcal{L}^2(\mathrm{G})$.
\end{prop}

\section{Grassmannian spin system and the group Laplacian}\label{physicsG}
In this section we consider two physical systems one on $\mathrm{T}^*\mathrm{U}(n)$ and the other one on $\mathrm{Gr}(n,2n)$. The first is a free particle moving on $\mathrm{U}(n)$ with a particular left-invariant metric. The second is a single-site spin system with a non-canonical choice of the Hamiltonian. As we shall see, the Grassmannian system gives a truncation of the free-particle problem, with bounded momenta at the classical level and a finite-dimensional Hilbert space at the quantum level.

We start with the following first-order action on $\mathrm{Gr}(n,2n)$:
\begin{align}
    \mathcal{S} &=\int dt\left[ i\mathrm{Tr}(\mathcal{U}^{\dagger}\dot{\mathcal{U}}) +\mathrm{Tr}\bigl(\mathrm{A}(\mathsf{K})\mathsf{K}\bigr)+\mathrm{Tr}\bigl(\Lambda(\mathcal{U}^{\dagger}\mathcal{U}-p\mathds{1}_n)\bigr)\right], \label{ActionOnGr}\\
    \mathsf{K} &:=i\left(\Pi(\mathcal{U}\mathcal{U}^{\dagger})-\frac p2\mathds{1}_n\right).\nonumber
\end{align}
Here $\mathcal{U}$ is a $2n\times n$ matrix, $\Lambda$ is a Hermitian matrix of Lagrange multipliers imposing a constraint $\mathcal{U}^{\dagger}\mathcal{U}=p\mathds{1}_n$, $\Pi$ extracts the lower-right $n\times n$ block and $p > 0$. The linear operator $\mathrm{A}$ is given by
\[
    \mathrm{A}(\mathsf{K})_{\alpha\beta} =\mathrm{A}_{\alpha\beta}\mathsf{K}_{\alpha\beta}, \qquad \mathrm{A}_{\alpha\beta} =\mathrm{A}_{\beta\alpha}>0, 
\]
where $\mathsf{K}_{\alpha\beta}$ are matrix elements of $\mathsf{K}$. With respect to the standard scalar product on $\mathfrak{u}(n)$, $\mathrm{A}$ is self-adjoint and positive definite.

The action \eqref{ActionOnGr} has the standard first-order form arising in the coherent-state description of spin systems \cite{Affleck_2022}. Here we are dealing with a single spin whose classical phase space is $\mathrm{Gr}(n,2n)$. The first term\footnote{Note that it can be regarded as a 1D analogue of Wess-Zumino term, by usual topological arguments on the `quantization' of the level in Wess-Zumino models here $p$ is integer in quantum theory, cf. \cite{Alvarez}.} in \eqref{ActionOnGr} gives a local Liouville one-form for \eqref{KKSsymplectic}, while the Hamiltonian is $-\mathrm{Tr}\bigl(\mathrm{A}(\mathsf{K})\mathsf{K}\bigr)$. It is positive-definite because $\mathsf{K}$ is anti-Hermitian and $\mathrm{A}$ is positive. The system \eqref{ActionOnGr} has the corresponding gauge symmetry $\mathcal{U}(t)\mapsto\mathcal{U}(t)\cdot h(t)$ for $h(t)\in\mathrm{U}(n)$. Note that, compared with Section~\ref{SymplecticGeometry}, we have absorbed the factor $\sqrt p$ into the normalization of $\mathcal{U}$.

We can now trace, at the classical level, the relation between
the system \eqref{ActionOnGr} on $\mathrm{Gr}(n,2n)$ and the free-particle problem on $\mathrm{U}(n)$, using the symplectomorphism $\Phi_p$ from Proposition~\ref{SymplectomorphismMap}. On the open dense subset $\mathcal{X}\subset\mathrm{Gr}(n,2n)$, we fix the gauge so that $\mathcal{U}$ takes the form \eqref{Subst1}, with the normalization just described. Then $\mathsf{K}$ in \eqref{ActionOnGr} will coincide with the Cayley momentum $\mathsf{K}$ of that proposition. The action
restricted to $\mathcal{X}$ therefore becomes
\begin{align}
    \mathcal{S}=\int dt\left[ -\mathrm{Tr}(\mathsf{K}\mathsf{U}^{\dagger}\dot{\mathsf{U}})+\mathrm{Tr}\bigl(\mathrm{A}(\mathsf{K})\mathsf{K}\bigr)\right].\label{CotangentParticleAction}
\end{align}
Eliminating $\mathsf{K}=\frac{1}{2}\mathrm{A}^{-1}(\mathsf{U}^{\dagger}\dot{\mathsf{U}})$ gives
\begin{align}
    \mathcal{S}&=\frac{1}{4}\int dt\, \mathrm{Tr}\left[ \mathrm{A}^{-1}(\dot{\mathsf{U}}^{\dagger}\mathsf{U}) \mathsf{U}^{\dagger}\dot{\mathsf{U}}\right]. \label{GeodesicAction}
\end{align}
This is the standard action of a free particle moving on $\mathrm{U}(n)$ equipped with the left-invariant metric
\begin{align}
    ds^2 =\mathrm{Tr}\left[\mathrm{A}^{-1}(d\mathsf{U}^{\dagger}\mathsf{U})\mathsf{U}^{\dagger}d\mathsf{U}\right].\label{InvariantParticleMetric}
\end{align}
Thus, on $\mathcal{X}$ the original system is equivalent\footnote{The complement of $\mathcal{X}$ has measure zero. Moreover, a classical trajectory starting in $\mathcal{X}$ never leaves it because the equation of motion preserves the eigenvalues of $\mathsf{K}$.} to the geodesic flow with bounded momenta, $\|\mathsf{K}\|_{\mathrm{op}}<p/2$. This bound is preserved by the dynamics, and the full geodesic flow is recovered as $p\to\infty$.

Then, at the classical level, the relation between the system \eqref{ActionOnGr} and the free-particle problem on $\mathrm{U}(n)$ can be stated as follows.
\begin{prop}
    For each $p>0$, the classical trajectories of \eqref{ActionOnGr} starting in $\mathcal{X} \subset\mathrm{Gr}(n,2n)$ are in one-to-one correspondence with the geodesics of $\mathrm{U}(n)$ equipped with the metric \eqref{InvariantParticleMetric} whose initial momentum satisfies $\|\mathsf{K}_0\|_{\mathrm{op}}<p/2$.
\end{prop}

Let us now turn to the quantum level. We write 
\begin{align}
    \mathsf{U} = \begin{pmatrix}
        \mathsf{u}\\
        \mathsf{v}
    \end{pmatrix}
\end{align}
where $\mathsf{u}$ and $\mathsf{v}$ are $n\times n$ matrices and let $\mathsf{u}_i^\alpha$ and $\mathsf{v}_i^\alpha$ denote their entries with row index $\alpha$ and column index $i$. From the first term in \eqref{ActionOnGr}, we see that upon canonical quantization the entries of $\mathcal{U}^{\dagger}$ and $\mathcal{U}$ become creation and annihilation operators respectively with the commutation relations
\[
    [\mathsf{u}_i^\alpha, (\mathsf{u}_j^\beta)^\dagger] =[\mathsf{v}_i^\alpha, (\mathsf{v}_j^\beta)^\dagger] =\delta_{ij}\delta_{\alpha\beta},
\]
with all other commutators vanishing. The usual
bosonic Fock space $\mathcal{F}$ is generated by $\mathsf{u}^{\dagger}$ and $\mathsf{v}^{\dagger}$ acting on the vacuum vector $|0\rangle$, which is annihilated by all $\mathsf{u}_i^\alpha$ and $\mathsf{v}_i^\alpha$. To obtain the Hilbert space $\mathcal{F}_p$ of \eqref{ActionOnGr} we must also impose the quantized form of the constraint $\mathcal{U}^{\dagger}\mathcal{U}=p\cdot \mathds{1}_n$. We denote the normally ordered operators by  
\begin{align}
    \mathsf{N}_{ij} =\sum_{\alpha=1}^n \left[(\mathsf{u}_i^\alpha)^\dagger\mathsf{u}_j^\alpha +(\mathsf{v}_i^\alpha)^\dagger\mathsf{v}_j^\alpha\right] \label{QuantumFrameConstraints}
\end{align}
and require $\mathsf{N}_{ij}|\psi\rangle=p\cdot\delta_{ij}|\psi\rangle$. The subspace $\mathcal{F}_p\subset\mathcal{F}$ of states satisfying these constraints, equipped with the inner product inherited from $\mathcal{F}$, is the Hilbert space obtained by quantizing the system \eqref{ActionOnGr}.

The space $\mathcal{F}_p$ is an irreducible representation of $\mathrm{SU}(2n)$, here the action of $\mathrm{SU}(2n)$ is generated by $\mathrm{S}^a := \mathrm{Tr}\left(\mathcal{U}^{\dagger}\tau^a \mathcal{U}\right)$, where $\tau^a$ are generators of $\mathfrak{su}(2n)$ in the defining representation. These operators commute with all $\mathrm{N}_{ij}$ and therefore preserve $\mathcal{F}_p$. As we shall see shortly, this is precisely the rectangular representation of Proposition~\ref{GrassmannianBorelWeil}. This oscillator realization of the geometric quantization discussed in Section~\ref{GrQuant} is known as Schwinger-Wigner quantization; see \cite{Tsvelik2003,Affleck_2022}.

Let us now explicitly describe $\mathcal{F}_p$. To this end, we use the polynomial realization of the creation and annihilation operators: $(\mathsf{u}_i^\alpha)^\dagger$ acts by multiplication by $w_i^\alpha$ and $(\mathsf{v}_i^\alpha)^\dagger$ by $z_i^\alpha$, while $\mathsf{u}_i^\alpha$ and $\mathsf{v}_i^\alpha$ act as $\partial_{w_i^\alpha}$ and $\partial_{z_i^\alpha}$ respectively. The vacuum $|0\rangle$ is represented by the constant polynomial $1$. Let $\mathsf{W}=\|w_i^\alpha\|_{\alpha,i}$ and $\mathsf{Z}=\|z_i^\alpha\|_{\alpha,i}$, with row index $\alpha$ and column index $i$. Then a state in $\mathcal{F}_p$ is represented by a polynomial $\mathrm{F}(\mathsf{W},\mathsf{Z})$ satisfying
\begin{align}
    \mathrm{F}(\mathsf{W}h,\mathsf{Z}h)=(\det h)^p\cdot\mathrm{F}(\mathsf{W},\mathsf{Z})\,,\qquad h\in\mathrm{GL}(n,\mathbb{C})\,.\label{PolynomialFrameCovariance}
\end{align}
As in Section~\ref{GrQuant}, these are homogeneous polynomials of degree $p$ in the Pl\"ucker coordinates $\Delta_I\bigl(\binom{\mathsf{W}}{\mathsf{Z}}\bigr)$, where $\text{I}$ is a set of $n$ row indices. This identifies $\mathcal{F}_p$ with the rectangular representation \eqref{RectangularRep}. Thus, for $p=2q$, we obtain $\mathcal{F}_{2q}\simeq\mathcal{H}_q$, with their invariant inner products agreeing up to an overall normalization. From now on, we consider only the case $p=2q$.

The Hamiltonian $-\mathrm{Tr}\bigl(\mathrm{A}(\mathsf{K})\mathsf{K}\bigr)$ involves only $\mathsf{v}$-oscillators, since $\Pi(\mathcal{U}\mathcal{U}^{\dagger}) =\mathsf{v}\mathsf{v}^{\dagger}$. It is then instructive to set $\mathsf{W}=\mathds{1}_n$ on the chart $\det\mathsf{W}\ne0$, using \eqref{PolynomialFrameCovariance}. Denoting the resulting polynomial by $f$, we can restore the full $\mathsf{W}$-dependence as follows\footnote{Although the right-hand side contains $\mathsf{W}^{-1}$, it extends across $\det\mathsf{W}=0$. Indeed, setting $\mathsf{W}=\mathds{1}_n$ sends each Pl\"ucker coordinate to a minor of $\mathsf{Z}$, up to sign, including the empty minor $1$. Thus $f$ is a linear combination of products of at most $p$ minors. For each such minor of $\mathsf{Z}\mathsf{W}^{-1}$, one factor of $\det\mathsf{W}$ restores the corresponding Pl\"ucker coordinate.}:
\begin{align}
    f(\mathsf{Z}):&=\mathrm{F}(\mathds{1}_n,\mathsf{Z}),\label{GaugeEvaluationAndReconstruction} \\
    \mathrm{F}(\mathsf{W},\mathsf{Z}) &=(\det\mathsf{W})^p\cdot f(\mathsf{Z}\mathsf{W}^{-1}). \label{Wrestoration}
\end{align}
In oscillator notation, evaluation at $\mathsf{W}=\mathds{1}_n$ sends the physical state represented by $\mathrm{F}$ to $f(\mathsf{v}^{\dagger})|0\rangle$. By $f(\mathsf{v}^{\dagger})$ we mean $f(\mathsf{Z})$ with each $z_i^\alpha$ replaced by $(\mathsf{v}_i^\alpha)^\dagger$. We shall work with the polynomial $f(\mathsf{Z})$ from now on. The original constraints $\mathsf{N}_{ij}$ apply to the reconstructed state $\mathrm{F}$, i.e. the condition on $f$ is precisely that \eqref{Wrestoration} be polynomial.

Comparing with Section~\ref{GrQuant}, and in particular \eqref{sectionsRep}, we find that the corresponding scalar representative and its restriction to $\mathrm{U}(n)$ are
\begin{align}
    \sigma(\mathsf{Z}) =\mathfrak{I}_q[f](\mathsf{Z}) &=(\det\mathsf{Z})^{-q}\cdot \mathrm{F}(\mathsf{Z},\mathds{1}_n) =(\det\mathsf{Z})^q \cdot f(\mathsf{Z}^{-1})\,, \label{sectionsAndFunctions}\\
    \phi_f(\mathsf{U}) :&=(r_q\sigma)(\mathsf{U}) =(\det\mathsf{U})^q \cdot f(\mathsf{U}^{-1}), \quad\text{for}\quad \mathsf{U}\in\mathrm{U}(n)\,.  \label{OscillatorStateToGroupFunction}
\end{align}
We now discuss the quantization of the Hamiltonian of the system \eqref{ActionOnGr}. Let us introduce the following operators 
\begin{align}
    \mathrm{E}_{\alpha\beta} :=\sum_i(\mathsf{v}_i^\alpha)^\dagger\mathsf{v}_i^\beta =\sum_i z_i^\alpha\frac{\partial}{\partial z_i^\beta}\,. \label{RowOscillatorGenerators}
\end{align}
With a particular choice of operator ordering, we take the quantum Hamiltonian to be 
\begin{align}
    \mathrm{H}_{2q} &=\sum_{\alpha,\beta}\mathrm{A}_{\alpha\beta} (\mathrm{E}_{\alpha\beta}-q\delta_{\alpha\beta})(\mathrm{E}_{\beta\alpha}-q\delta_{\alpha\beta})\nonumber\\
    &= \sum_{\alpha,\beta}\mathrm{A}_{\alpha\beta} \mathrm{E}_{\alpha\beta}\mathrm{E}_{\beta\alpha} -2q\sum_\alpha\mathrm{A}_{\alpha\alpha} \mathrm{E}_{\alpha\alpha} +q^2\sum_\alpha\mathrm{A}_{\alpha\alpha}\,. \label{CenteredQuantumHamiltonian}
\end{align}
Operators $\mathrm{E}_{\alpha\beta}$ commute with the constraints $\mathsf{N}_{ij}$ and, thus, $\mathrm{H}_{2q}$ preserves $\mathcal{F}_{2q}$. The state\footnote{Restoring $\mathsf{W}$-dependence, $|\psi_0\rangle = (\det\mathsf{W})^q(\det\mathsf{Z})^q|0\rangle$.} $|\psi_0\rangle =(\det\mathsf{Z})^q|0\rangle$ has energy zero. Under the identification \eqref{OscillatorStateToGroupFunction}, it corresponds to the constant function $1$ on $\mathrm{U}(n)$.

Since the quantum Hamiltonian acts only on the $\mathsf{Z}$ variables, evaluation of $\mathrm{F}(\mathsf{W},\mathsf{Z})$ at $\mathsf{W}=\mathds{1}_n$ intertwines its action and therefore preserves eigenvalues. We will now use \eqref{sectionsAndFunctions} to identify the action of $\mathrm{H}_{2q}$ on $\mathcal{H}_q\simeq\mathcal{F}_{2q}$. To this end, introduce\footnote{Here we have changed the role of greek and latin indices. Thus, $\mathrm{E}_{\alpha\beta}$ acts on rows, whereas $\mathrm{L}_{\alpha\beta}$ acts on columns.}
\begin{align}
    \mathrm{L}_{\alpha\beta} :=\sum_i z_\alpha^i\frac{\partial}{\partial z_\beta^i}\,.
\end{align}
These are left-invariant holomorphic vector fields on $\mathrm{GL}(n,\mathbb{C})$ \cite[Section~1.4.3]{GoodmanWallach2009}. Then a direct calculation gives
\begin{align}
    \mathfrak{I}_q[\left(\mathrm{E}_{\alpha\beta}-q\delta_{\alpha\beta}\right)f](\mathsf{Z}) = -\mathrm{L}_{\beta\alpha}\mathfrak{I}_q[f](\mathsf{Z}) = -\mathrm{L}_{\beta\alpha}\,\sigma(\mathsf{Z})\,.
\end{align}
Using $\mathrm{A}_{\alpha\beta} = \mathrm{A}_{\beta\alpha}$, we therefore obtain 
\begin{align}
    &\mathfrak{I}_q[\mathrm{H}_{2q}\,f](\mathsf{Z}) = -\widetilde{\Delta}\,\sigma(\mathsf{Z})\,,\\
    &\text{where}\quad -\widetilde{\Delta}:= \sum_{\alpha,\beta}\mathrm{A}_{\alpha\beta} \mathrm{L}_{\alpha\beta}\mathrm{L}_{\beta\alpha}\nonumber\,.
\end{align}
As discussed in Section~\ref{GrQuant}, $\sigma(\mathsf{Z})$ is a holomorphic extension of its restriction to $\mathrm{U}(n)$. The usual expression for the Laplace-Beltrami operator in terms of left-invariant vector fields \cite{Urakawa1979} identifies the restriction of $-\widetilde{\Delta}$ to $\mathrm{U}(n)$ with $-\Delta$ for the metric \eqref{InvariantParticleMetric}. Thus, $-\widetilde{\Delta}$ is its holomorphic extension to $\mathrm{GL}(n,\mathbb{C})$. Combining the above observations, we arrive at
\begin{align}
    r_q\circ\mathfrak{I}_q[\mathrm{H}_{2q}\,f] = -\Delta \,r_q[\sigma]\,.\label{HamiltonIntertwin}
\end{align}
In particular, since the images $r_q(\mathcal{H}_q)$ are nested (cf. \eqref{FinitePeterWeylDecomposition}), it follows that $\operatorname{Spec}(\mathrm{H}_{2q})\subseteq\operatorname{Spec}(\mathrm{H}_{2(q+1)})$, where $\mathrm{Spec}$ denotes the spectrum of the respective operator. 

We can now state the main proposition about the relation at the quantum level between the system \eqref{ActionOnGr} on $\mathrm{Gr}(n,2n)$ and the free-particle problem on $\mathrm{U}(n)$ equipped with the metric \eqref{InvariantParticleMetric}. 
\begin{prop}\label{SpectralGrassmannianApproximation}
    For every $q\in\mathbb{N}_0$, the isometric embedding $\mathcal{E}_q:\mathcal{H}_q\hookrightarrow \mathcal{L}^2(\mathrm{U}(n))$ unitarily identifies the quantum Hamiltonian $\mathrm{H}_{2q}$ with the restriction of $-\Delta$ to $\mathcal{E}_q(\mathcal{H}_q)$. Every eigenfunction of $-\Delta$ is contained in $\mathcal{E}_q(\mathcal{H}_q)$ for all sufficiently large $q$. Thus,
    \begin{align}
        \lim_{q\to\infty}\mathrm{Spec}(\mathrm{H}_{2q}) = \mathrm{Spec}(-\Delta)\,\nonumber
    \end{align}
    with the full multiplicity of each eigenvalue attained for sufficiently large $q$.
\end{prop}
\begin{proof}
    The only point that needs clarification is the relation between $\mathcal{E}_q$ and $r_q$. They differ by a positive scalar on each $\mathcal{V}_\lambda$ block in $\mathcal{H}_q$, cf.~\eqref{FinitePeterWeylDecomposition}. Both $\mathrm{H}_{2q}$ and $-\Delta$ preserve these blocks, so this rescaling preserves the intertwining relation \eqref{HamiltonIntertwin}. Since $\mathcal{E}_q$ is isometric, the claimed unitary equivalence follows.
\end{proof}

\subsection{Integrable case.} The upshot of the above discussion is that finding the spectrum of $-\Delta$ is equivalent to studying the spectra of $\mathrm{H}_{2q}$ for all $q$. For each finite $q$, this reduces to a finite-dimensional matrix eigenvalue problem. However, studying the limit $q\to\infty$ directly through these matrices is difficult and this description gives us little control over the properties of the full spectrum. We would therefore like to find an alternative analytical approach to the spectral problem for $\mathrm{H}_{2q}$ that allows us to study this limit.

For arbitrary $\mathrm{A}_{\alpha\beta}$, it is not clear how to find such an approach. There is, however, a special case that is distinguished by the known integrability of the classical system
\begin{align}
    \mathrm{A}_{\alpha\beta} = \frac{a_\alpha - a_\beta}{b_\alpha - b_\beta} > 0,\qquad \alpha\neq\beta\,.\label{ManakovCase}
\end{align}
Here $a_\alpha,b_\alpha$ are real and the $b_\alpha$ are distinct. The diagonal coefficients remain arbitrary positive numbers. Classically, on the side of the free particle, this choice corresponds to the Manakov-Mishchenko-Fomenko family of integrable geodesic flows on $\mathrm{U}(n)$ \cite{Manakov_1977,Mishchenko_1970,MiFom}. Consequently, the system on $\mathrm{Gr}(n,2n)$ is also classically integrable on the open dense subset $\mathcal{X}$. This gives us a reason to expect that integrability will also be presented at the quantum level.

To investigate this possibility, let us return to the Grassmannian side. It turns out that $\mathrm{H}_{2q}$ can be expressed in terms of Gaudin Hamiltonians \cite{gaudin_1976, Jurco1990-jb, GaudinBook}. To show this, let us define the following operators 
\begin{align}
    &\mathrm{J}^{\alpha}_{ij} =(\mathsf{v}_i^\alpha)^\dagger\mathsf{v}_j^\alpha\,,  && \Omega_{\alpha\beta} =\sum_{i,j}\mathrm{J}^{\alpha}_{ij} \mathrm{J}^{\beta}_{ji}\,,&&\mathrm{N}_\alpha=\sum_i\mathrm{J}^{\alpha}_{ii} =\mathrm{E}_{\alpha\alpha}\,.
\end{align}
The operator $\Omega_{\alpha\beta}$ can equivalently be written as
\begin{align}
    \Omega_{\alpha\beta}=\sum_a\mathsf{S}^{a}_\alpha \mathsf{S}^{a}_\beta\quad\text{for}\quad\mathsf{S}^{a}_\alpha =\sum_{i,j}(\mathsf{v}_i^\alpha)^\dagger \mathrm{T}^a_{ij}\mathsf{v}_j^\alpha\,, \label{SpinRepresentation}
\end{align}
where $i\,\mathrm{T}^a$ are generators of $\mathfrak{u}(n)$ in the defining representation and we normalize them as $\mathrm{Tr}\left(\mathrm{T}^a\mathrm{T}^b\right)=\delta^{ab}$. 

Using this notation and the identity $\mathrm{E}_{\alpha\beta}\mathrm{E}_{\beta\alpha}=\Omega_{\alpha\beta}+\mathrm{N}_\alpha$ for $\alpha\ne\beta$, we can rewrite the Hamiltonian $\mathrm{H}_{2q}$ for the coefficients \eqref{ManakovCase} as follows 
\begin{align}
    &\mathrm{H}_{2q} = \sum_{\alpha = 1}^n \left(2a_\alpha \mathrm{H}_\alpha +\mathrm{A}_{\alpha\alpha}(\mathrm{N}_\alpha - q)^2\right)+ \sum_{\alpha <\beta}\mathrm{A}_{\alpha\beta}(\mathrm{N}_\alpha+\mathrm{N}_\beta)\,,
    \\
    &\text{where}\quad \mathrm{H}_{\alpha} = \sum_{\beta\ne\alpha}
       \frac{\Omega_{\alpha\beta}}{b_\alpha-b_\beta}.\nonumber
\end{align}
The operators $\mathrm{H}_\alpha$ are the rational $\mathfrak{u}(n)$ Gaudin Hamiltonians \cite{Feigin1994-ag} (cf. \eqref{SpinRepresentation}). They commute with one another and with all $\mathrm{N}_\alpha$. Moreover, both $\mathrm{H}_\alpha$ and $\mathrm{N}_\alpha$ commute with all $\mathsf{N}_{ij}$ and therefore preserve $\mathcal{F}_{2q}$.

To determine the corresponding Gaudin model, we must also specify the Hilbert space on which $\mathrm{H}_\alpha$ act. We can do this by considering the subspace $\mathrm{V}_{\mathbf{m}}$ of the $\mathsf{v}$-oscillator Fock space on which $\mathrm{N}_\alpha=m_\alpha$, with $m_\alpha\in\mathbb{N}_0$ and $\mathbf{m}=(m_1,\ldots,m_n)$. From the representation-theoretic point of view,
\begin{align}
    \mathrm{V}_{\mathbf{m}}
    =\bigotimes_{\alpha=1}^n
    \underbrace{\begin{ytableau}
        ~ & ~ & \dots & ~
    \end{ytableau}}_{m_\alpha\ \text{boxes}}^{\alpha}\,,
\end{align}
where the row of $m_\alpha$ boxes denotes the $m_\alpha$-th symmetric power of the fundamental representation of $\mathrm{U}(n)$. In this sense, we have a spin system with $n$ sites labelled by $\alpha$. At each site, the action of $\mathrm{U}(n)$ is generated by $\{\mathsf{S}^a_\alpha\}_{a=1}^{\dim\mathfrak{u}(n)}$.

To relate this space to $\mathcal{F}_{2q}$, we must also impose the constraints $\mathrm{N}_{ij}=2q\cdot\delta_{ij}$. Fixing $m_\alpha$ does not determine the level $q$. For a chosen $q$, the reconstruction \eqref{Wrestoration} defines a physical state precisely when it extends to a polynomial in $\mathsf{W}$ and $\mathsf{Z}$. This requires $0\leq m_\alpha\leq2q$, but these bounds alone are not sufficient. Thus, the sector of $\mathcal{F}_{2q}$ with fixed $m_\alpha$ is identified with the subspace of $\mathrm{V}_{\mathbf{m}}$ satisfying this polynomiality condition. The Gaudin Hamiltonians preserve this subspace.

For fixed $\mathbf{m}$, the oscillator Hamiltonian $\mathrm{H}_{2q}$ acts on the full space $\mathrm{V}_{\mathbf{m}}$ as
\begin{align}
    \mathrm{H}_{2q}|_{\mathrm{V}_{\mathbf{m}}} = \sum_{\alpha=1}^n(2a_{\alpha}\mathrm{H}_\alpha|_{\mathrm{V}_{\mathbf{m}}} +\mathrm{A}_{\alpha\alpha}(m_{\alpha}-q)^2 )+ \sum_{\alpha < \beta}\mathrm{A}_{\alpha\beta}(m_\alpha+m_\beta)\,.
\end{align}
The Gaudin Hamiltonians on the full tensor product are independent of $q$. The explicit $q$-dependence appears only in the second term, while $q$ also determines the admissible subspace of $\mathrm{V}_{\mathbf{m}}$.

Thus, the physical spectral problem in the sector with fixed $\mathbf{m}$ reduces to the corresponding Gaudin spectral problem on the admissible subspace. This gives an analytical approach through the Bethe ansatz. We refer to \cite{Feigin1994-ag,BABUJIAN_1994,Mukhin2007-rl} for the Bethe ansatz construction and its properties. 

To find the whole spectrum of $\mathrm{H}_{2q}$, we consider all sectors with $0\leq m_\alpha\leq2q$, retaining the admissible subspace in each tensor product. We summarize this discussion in the following proposition
\begin{prop}\label{FiniteGaudinLaplacianCorrespondence}
    Let $f\in\mathrm{V}_{\mathbf{m}}$ be a non-zero common eigenvector of the Gaudin Hamiltonians $\mathrm{H}_\alpha f=\varepsilon_\alpha f$, admissible at level $q$. Then
    \begin{align}
        \mathrm{F}(\mathsf{W},\mathsf{Z})
        &=(\det\mathsf{W})^{2q}
          \cdot f(\mathsf{Z}\mathsf{W}^{-1}),&
        \phi_f(\mathsf{U})
        &=(\det\mathsf{U})^q \cdot f(\mathsf{U}^{-1})
    \end{align}
    define, respectively, an eigenstate of the quantum Hamiltonian $\mathrm{H}_{2q}$ of the system \eqref{ActionOnGr} and an eigenfunction of $-\Delta$, with the same eigenvalue
    \begin{align}
        \mathsf{E}= \sum_{\alpha=1}^n (2a_{\alpha}\varepsilon_\alpha +\mathrm{A}_{\alpha\alpha}(m_{\alpha}-q)^2 )+ \sum_{\alpha < \beta}\mathrm{A}_{\alpha\beta}(m_\alpha+m_\beta).
    \end{align}
    The full spectrum of $\mathrm{H}_{2q}$ is obtained by considering all common Gaudin eigenvectors in the admissible sectors of $\mathrm{V}_{\mathbf{m}}$, with $0\leq m_\alpha\leq2q$.
\end{prop}
There is a natural inclusion from $\mathrm{V}_{\mathbf{m}}$ into $\mathrm{V}_{\mathbf{m}'}$, where $m_\alpha'=m_\alpha+1$. It maps the admissible subspace at level $q$ into the admissible subspace at level $q+1$. In the polynomial realization, it is given by
\begin{align}
    f(\mathsf{Z}) &\longmapsto(\det\mathsf{Z})\cdot f(\mathsf{Z})\,, \nonumber\\
    \mathrm{F}(\mathsf{W},\mathsf{Z}) &\longmapsto (\det\mathsf{W})(\det\mathsf{Z})\cdot \mathrm{F}(\mathsf{W},\mathsf{Z})\,.\nonumber
\end{align}
The corresponding functions $\phi_f$ on $\mathrm{U}(n)$ remain unchanged. Consequently, this inclusion preserves the eigenvalue of the full Hamiltonian\footnote{The individual eigenvalues $\varepsilon_\alpha$ of $\mathrm{H}_\alpha$ shift according to $\varepsilon_\alpha\mapsto\varepsilon_\alpha-\sum_{\beta\ne\alpha}\frac{1}{b_\alpha-b_\beta}$.}. By Proposition~\ref{SpectralGrassmannianApproximation}, considering all levels $q$ and all admissible sectors recovers the full spectrum of $-\Delta$. Thus, the large-$q$ problem can be organized by letting $q$ and all $m_\alpha$ tend to infinity while keeping $q-m_\alpha$ fixed, and then considering all possible values of these integers.

The scheme described above is technically cumbersome because we have to identify admissible subspaces in $\mathrm{V}_{\mathbf{m}}$. However, we can slightly modify the procedure to avoid this step. To this end, for given $m_\alpha$, we choose $q$ sufficiently large\footnote{A sufficient condition is $2q\geq\sum_\alpha m_\alpha$.} so that the whole space $\mathrm{V}_{\mathbf{m}}$ is admissible, and find the eigenvalues of $\mathrm{H}_{2q}$ on this space. For a corresponding eigenfunction $\phi_f$ of $-\Delta$ with eigenvalue $\mathsf{E}$, we then have, for every $l\in\mathbb{Z}$,
\begin{align}
    &-\Delta\left((\det \mathsf{U})^l \phi_f\right) = \mathsf{E}_l \cdot(\det \mathsf{U})^l \phi_f\,,\\
    &\text{where}\quad \mathsf{E}_l = \mathsf{E} + \sum_{\alpha=1}^n (2(q-m_\alpha)+l)l \cdot\mathrm{A}_{\alpha\alpha}\,. \nonumber
\end{align}
In particular, if $f$ was originally admissible at level $q_0$, taking $l=q_0-q$ recovers its $\mathrm{U}(n)$-function at that level.

Thus, we consider all possible $m_\alpha\geq0$ and all determinant twists $l\in\mathbb{Z}$ to find the full spectrum of $-\Delta$. To avoid counting the same states more than once, we decompose $\mathrm{V}_{\mathbf{m}}$ into irreducible representations and retain only irreducible components whose Young diagrams contain no full column of $n$ boxes. Such a column corresponds to a determinant factor, which is already accounted for by the twists above. 

\subsection{$\mathrm{SO}(n)$ and $\mathrm{Sp}(n)$ cases.}

Let us now briefly discuss the $\mathrm{SO}(n)$ and $\mathrm{Sp}(n)$ cases, keeping the notation of Section~\ref{geometrySOSpCases}. As before, we use their embeddings into $\mathrm{U}(\mathrm{N})$, with $\mathrm{N}=n$ and $\mathrm{N}=2n$, respectively. We assume that the positive self-adjoint operator $\mathrm{A}$ preserves $\mathfrak{g}$. Then the classical construction is obtained by restricting to $\mathsf{U}\in\mathrm{G}$ and $\mathsf{K}\in\mathfrak{g}$. Using Proposition~\ref{SymplectomorphismMapG}, one can show that the system on $\mathcal{M}_{\mathrm{G}}$, restricted to its open dense graph locus $\mathcal{X}_{\mathrm{G}}$, is equivalent to the free-particle problem on $\mathrm{G}$ with the left-invariant metric
\begin{align}
    ds^2=\mathrm{Tr}\left[ \mathrm{A}^{-1}(d\mathsf{U}^{\dagger}\mathsf{U}) \mathsf{U}^{\dagger}d\mathsf{U} \right]\quad\text{for}\quad \mathsf{U} \in \mathrm{G}\label{InvMetricOnG}
\end{align}
and the momentum bound $|\mathsf{K}|_{\mathrm{op}}<p/2$. This bound is preserved by the dynamics and disappears as $p\to\infty$.

At the quantum level, we work with the spaces $\mathcal{H}^{\mathrm{G}}_p$ introduced in Section~\ref{RepSOandSp}. Their polynomial description is obtained by restricting the graph coordinate $\mathsf{Z}$ to $\mathrm{G}_{\mathbb{C}}$. Since $\det\mathsf{Z}=1$, the determinant factors in \eqref{sectionsAndFunctions} are absent, and the correspondence becomes simply
\[
\sigma(\mathsf{Z})=f(\mathsf{Z}^{-1}),
\qquad
\phi_f(\mathsf{U})=f(\mathsf{U}^{-1}).
\]
In particular, we do not need to restrict to even $p$.

We quantize the quadratic Hamiltonian using the infinitesimal $\mathrm{G}$-action, following the invariant-vector-field construction from Section~\ref{physicsG}. This defines the Hamiltonian $\mathrm{H}^{\mathrm{G}}_p$ using the same quadratic form, now on $\mathfrak{g}$. Correcting the normalization on each irreducible component in $\mathcal{H}^\mathrm{G}_p$ therefore gives an equivariant isometric embedding $\mathcal{E}^{\mathrm{G}}_p: \mathcal{H}^\mathrm{G}_p \hookrightarrow\mathcal{L}^2(\mathrm{G})$ satisfying
\[
\mathcal{E}^{\mathrm{G}}_p\,\mathrm{H}^{\mathrm{G}}_p
=-\Delta_{\mathrm{G}}\,\mathcal{E}^{\mathrm{G}}_p\,,
\]
where $\Delta_{\mathrm{G}}$ is the Laplace-Beltrami operator for the metric above. Thus, $\mathrm{H}^{\mathrm{G}}_p$ is unitarily equivalent to the restriction of $-\Delta_{\mathrm{G}}$ to the finite-dimensional subspace $\mathcal{E}^{\mathrm{G}}_p(\mathcal{H}^{\mathrm{G}}_p)$. As in the unitary case, these subspaces recover every eigenspace for sufficiently large $p$, and
\[
\lim_{p\to\infty}\mathrm{Spec}(\mathrm{H}^{\mathrm{G}}_p)
=\mathrm{Spec}(-\Delta_{\mathrm{G}}).
\]
As in the $\mathrm{U}(n)$ case, the spectrum of $\mathrm{H}^\mathrm{G}_p$ for metrics of Manakov-Mishchenko-Fomenko type can be studied using methods of quantum integrability.

\section{Conclusion and outlook}
In this work, we have considered one-dimensional sigma models on the compact classical Lie groups $\mathrm{U}(n),\mathrm{SO}(n)$ and $\mathrm{Sp}(n)$ equipped with left-invariant metrics. We have shown that these models can be approximated by spin systems on the corresponding maximal Grassmannians. At the classical level, solutions of the Grassmannian equations of motion describe geodesics with a momentum bound set by the spin parameter. At the quantum level, the spin Hamiltonian is unitarily equivalent to an exact finite-dimensional truncation of the sigma model Hamiltonian $-\Delta$. As the spin parameter tends to infinity, the momentum domains exhaust the cotangent bundle and the quantum truncations recover the full Laplace-Beltrami spectrum. For the Manakov-Mishchenko-Fomenko metrics, this relation leads to spectral problems for rational Gaudin-type Hamiltonians, which can be studied using the Bethe ansatz. As we have seen, the construction rests on a geometric observation: an open dense subset of the Grassmannian is symplectomorphic to a bounded-momentum neighborhood of the zero section in the cotangent bundle of the target space.

It would be interesting to generalize this construction to exceptional Lie groups and to other homogeneous spaces. While an analogue of the Grassmannian construction for exceptional groups remains unclear, the second direction looks particularly promising for homogeneous spaces $\mathrm{G}/\mathrm{H}$ of the classical groups considered in this work, where $\mathrm{H}$ is a closed subgroup. Indeed, for a left-invariant metric on $\mathrm{G}$ that is also right-$\mathrm{H}$-invariant, geodesics on $\mathrm{G}/\mathrm{H}$ are projections of horizontal geodesics on $\mathrm{G}$, while the Laplace-Beltrami operator is obtained by restricting the group Laplacian to right-$\mathrm{H}$-invariant functions. Thus, both problems can in principle be studied using the corresponding results for the group. However, extracting the relevant geodesics and eigenfunctions may be technically complicated.

A direct construction of the related spin system could therefore be useful. A natural starting point is the identification
\[
    \mathrm{T}^*(\mathrm{G}/\mathrm{H}) \simeq \mathrm{T}^*\mathrm{G}\sslash \mathrm{H}\,.
\]
On the Grassmannian side, the same procedure gives a compact reduced space $\mathrm{X}:=\mathcal{M}_{\mathrm{G}}\sslash \mathrm{H}$, which need not be smooth. Here we use $\mathcal{M}_{\mathrm{G}}$ and $\Phi_p$ uniformly for the corresponding Grassmannian and symplectomorphism in all three cases. Since $\Phi_p$ is equivariant, it descends to the reduced open subsets. Schematically, we have
\begin{align}
    \begin{array}{ccc}
        \mathcal{X}_{\mathrm{G}} \subset\mathcal{M}_{\mathrm{G}} &\xrightarrow{\quad\Phi_p\quad}& \mathrm{G}\times\mathfrak{G}_p\\
        \bigg\downarrow\sslash\mathrm{H} && \bigg\downarrow\sslash\mathrm{H}\\
        \mathcal{X}_{\mathrm{G}} \sslash\mathrm{H} &\xrightarrow{\quad\Phi_p^{\mathrm{H}}\quad} & (\mathrm{G}\times\mathfrak{G}_p)\sslash\mathrm{H}\,.
    \end{array}
\end{align}
The lower-right space is a bounded-momentum domain in $\mathrm{T}^*(\mathrm{G}/\mathrm{H})$. At the quantum level, equivariance likewise allows us to restrict our finite-dimensional approximations to $\mathrm{H}$-invariant states. The main problem is then to describe $\mathrm{X}$ and its quantization explicitly and to determine whether the resulting system admits a useful spin-chain description. For flag manifolds, spin systems whose phase spaces are products of unitary Grassmannians are already known \cite{Bykov:2024tvb,Bykov2026Sigma}. It would be interesting to understand their relation to this reduction.

Another direction is a field-theoretic generalization. One possibility is to seek a Haldane-type continuum limit of `long' spin chains based on our `short' spin chain construction. Another is to replace finite-dimensional Lie groups by infinite-dimensional ones, such as loop groups and their central extensions or the Virasoro-Bott group. This would require suitable analogues of the phase spaces and quantization used here. We plan to return to these questions in future work.

\vspace{1cm}
\textbf{Acknowledgments.}
I am indebted to D.~Bykov for his support. I would like to thank A.~Bychkov, M.~Gritskov, I.~Kalinichenko, V.~Krivorol, A.~Litvinov, N.~Tyurin for valuable discussions and V.~Lunts for hospitality during his summer workshop, where this work was conceived. This work was supported by the Russian Science Foundation grant № 25-72-10177 (\href{https://rscf.ru/en/project/25-72-10177/}{\emph{https://rscf.ru/en/project/25-72-10177/}}).

\vspace{0.3cm}    
    \setstretch{0.8}
    \setlength\bibitemsep{5pt}
    \printbibliography
\end{document}

2d models???, infinite-dimensional groups??? a general question to Kirillov orbit method: how to derive branching rules from the orbit perspective? Berenstein works (on c=1 theory also)